\documentclass[journal]{IEEEtran}

\usepackage{cite}
\usepackage{amsmath,amssymb,amsfonts}
\usepackage{algorithmic}
\usepackage{algorithm}
\usepackage{graphicx}
\usepackage{textcomp}
\usepackage{xcolor}
\usepackage[normalem]{ulem}
\usepackage{booktabs}   % For better looking tables
\usepackage{multirow}   % For multi-row cells in tables
\usepackage[caption=false,font=footnotesize,labelfont=rm,textfont=rm]{subfig}     % For sub-figures (Fig. 1a, 1b)
\usepackage{bm}         % For bold math symbols (\bm{H})
\usepackage{url}
\usepackage{stfloats}   % For double-column floats at bottom of page
\usepackage{threeparttable} % For table notes
\usepackage{diagbox}    % For diagonal headers in tables
\usepackage{makecell}   % For line breaks in table cells

\newif\ifshowchanges
\showchangesfalse
\DeclareRobustCommand{\added}[1]{%
  \ifshowchanges\textcolor{red}{#1}\else#1\fi}
\DeclareRobustCommand{\deleted}[1]{}
\DeclareRobustCommand{\replaced}[2]{\added{#1}}
\DeclareRobustCommand{\reviewtag}[1]{}

\definecolor{newcolor}{rgb}{.8,.349,.1}
\begin{document}

\title{\fontsize{24}{28}\selectfont End-to-End SIP-OFDM Neural Transceiver with Dual-Axis Time-Frequency Token Mixing for High-Mobility MIMO Systems}

\author{Zhaoxu Wang, 
Zhen Gao, 
Ziwei Wan, 
Li Qiao, 
Michail Matthaiou, \IEEEmembership{Fellow, IEEE}, 
and Robert Schober,~\IEEEmembership{Fellow,~IEEE}
% and H. Vincent Poor,~\IEEEmembership{Life Fellow,~IEEE} 
%
        % <-this % stops a space
% \thanks{Manuscript received ...; revised ...}
% \thanks{The authors are with ... (e-mail: ...).}
}

% The paper headers
% \markboth{Journal of \LaTeX\ Class Files,~Vol.~14, No.~8, August~2021}
% {Shell \MakeLowercase{\textit{et al.}}: A Sample Article Using IEEEtran.cls for IEEE Journals}

\maketitle

\bstctlcite{BSTcontrol}

\begin{abstract}
In high-mobility multiple-input multiple-output (MIMO) orthogonal frequency division multiplexing (OFDM) systems, time-selective fading can cause the channel to evolve rapidly within a transmission frame. This evolution causes channel aging and a growing mismatch between the precoder and the instantaneous channel. It also induces inter-carrier interference (ICI). Denser orthogonal reference signals can mitigate these effects but incur additional pilot overhead. To address this challenge, we investigate a superimposed-pilot (SIP)-OFDM transceiver for multi-stream MIMO transmission, which does not reserve dedicated pilot resource elements and jointly optimizes the SIP phase pattern and pilot-data power allocation. The transmit SIP-OFDM waveform and the neural receiver are jointly optimized in an end-to-end manner. At the receiver, the received SIP-OFDM observation and the known pilot associated with each time-frequency resource element (RE) are projected into RE-wise embeddings and arranged as a two-dimensional time-frequency token grid. Positional information and signal-to-noise ratio (SNR) context are then incorporated into this grid. We develop a dual-axis time-frequency mixer that performs factorized token mixing by separately modeling interactions along the frequency and time axes, while SNR-conditioned calibration and adaptive gating regulate the interactions and fuse the two representations. Simulation results show that the proposed scheme achieves a lower bit error rate and higher goodput than conventional OFDM receivers and learning-based SIP baselines in high-mobility channels, while maintaining robustness under unseen velocity ranges and clustered delay line (CDL) profiles. An ablation study further shows that jointly learning the SIP phase pattern and pilot-data power allocation provides an additional gain over learning the power allocation alone.
\end{abstract}


\section{Introduction}
\begin{figure*}
    \centering
    \includegraphics[width=\textwidth, keepaspectratio, trim= 1.5cm 0.7cm 1cm 0.4cm, clip]{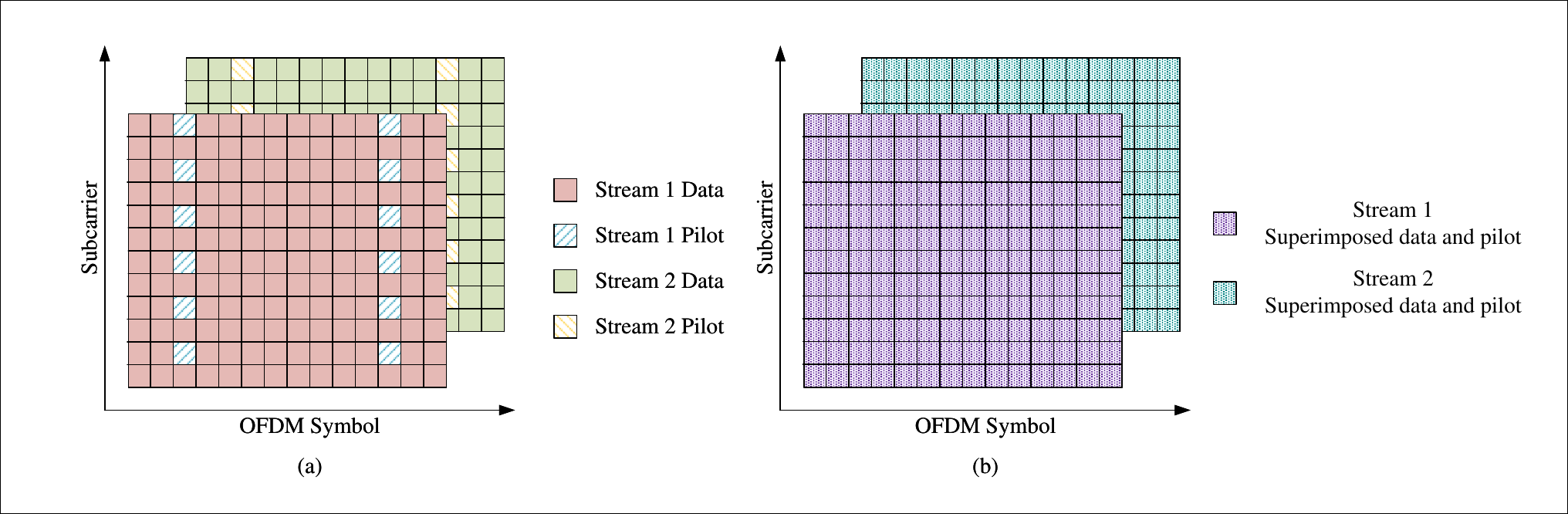}
    \caption{Comparison of (a) orthogonal pilot allocation and (b) superimposed pilot allocation.}
    \label{fig:pilot_pattern}
\end{figure*}

\IEEEPARstart{W}{ith} the rapid evolution of wireless communication systems towards the sixth generation (6G) \cite{what2014,vision2020}, reliable transmission over high-mobility links remains an important design objective. Such links arise in vehicular networks and low-altitude unmanned aerial vehicle (UAV) applications~\cite{li2025embodied}, near-space communications~\cite{liu2025nearspace}, and low earth orbit (LEO) satellite communications. In these scenarios, signal transmission experiences both frequency-selective and time-selective fading, which can significantly degrade transmission performance \cite{deep2022}. In fifth-generation (5G) systems, the \reviewtag{R2-10(b)}\added{channel state information (}CSI\added{)} used for precoding is updated at discrete instants, and the corresponding precoders are retained between successive updates. However, owing to time-selective fading, the channel can vary within a single frame \cite{accurate2022}, resulting in channel aging \cite{effects2013} and a progressively increasing mismatch between the precoder and the instantaneous channel \cite{chopra2018}. This effect is more pronounced in high-mobility scenarios \cite{qin2022}. As a remedy, demodulation reference signals (DMRS) are deployed to update outdated channel estimates and track rapid channel variations. By increasing the density of DMRS in the time domain, the receiver can better track the rapid channel variations and thus combat channel aging. However, conventional \reviewtag{R2-10(b)}\added{orthogonal frequency division multiplexing (}OFDM\added{)} relies on orthogonal pilot patterns \cite{channel2002}, as shown in Fig.~\ref{fig:pilot_pattern}(a), where pilots and data occupy disjoint \reviewtag{R2-10(b)}\replaced{resource elements (REs)}{resource elements}. Consequently, increasing the DMRS density reduces the resources available for data transmission and leads to a substantial throughput loss. Sparsity-based channel estimation has been used to reduce pilot overhead in broadband terahertz massive multiple-input multiple-output (MIMO) systems~\cite{wan2021holographic}. In high-mobility OFDM, tracking rapid channel variations can still require frequent pilot transmissions~\cite{gao2024grantfree}, motivating transceiver designs that improve throughput while maintaining reliable detection.

\subsection{Related Work}

To combat fast time-varying channels, various advanced waveform designs have been proposed \cite{orthogonal2017,orthogonal2021,orthogonal2016,frequencymodulated2023,overheadfree2023,afdm2021,affine2023}.
The most pertinent example is orthogonal time frequency space (OTFS) modulation \cite{orthogonal2017,orthogonal2021}, which converts the doubly-selective fading channel in the time-frequency domain into a quasi-static channel representation in the delay-Doppler domain, thereby achieving robust transmission under high-mobility conditions. Subsequent work analyzed the error performance of coded OTFS and identified a trade-off between coding and diversity gains~\cite{Li2021performance}.
Furthermore, affine frequency division multiplexing (AFDM) \cite{afdm2021,affine2023} utilizes the discrete affine Fourier transform (DAFT) to modulate signals onto a set of orthogonal chirp basis functions. By flexibly tuning the DAFT parameters, these basis functions can be aligned with the delay-Doppler profile of the channel, thereby achieving full diversity and superior path resolvability in high-mobility environments. Orthogonal chirp division multiplexing (OCDM) uses the discrete Fresnel transform~\cite{orthogonal2016,wan2026ocdm}, which is a special case of the DAFT~\cite{affine2023}.
Recently, a new waveform named frequency-modulated OFDM (FM-OFDM) \cite{frequencymodulated2023} was proposed, which integrates frequency modulation with the traditional OFDM framework to generate a multi-carrier waveform with constant envelope. This design demonstrates improved robustness against Doppler effects while providing a low peak-to-average power ratio (PAPR). For channel estimation, training symbols can be embedded in the phase of the FM-OFDM signal~\cite{overheadfree2023}.
These waveforms \cite{orthogonal2017,orthogonal2021,orthogonal2016,frequencymodulated2023,overheadfree2023,afdm2021,affine2023} typically require changes to transmitter and receiver processing and may also affect the frame structure. In contrast, a complementary OFDM-compatible approach is to retain the conventional OFDM time-frequency grid while improving the utilization of pilot resources.

 Superimposed pilots (SIP)~\cite{superimposed2002} offer a complementary approach. As illustrated in Fig.~\ref{fig:pilot_pattern}(b), the SIP scheme superimposes pilot sequences directly onto the payload data across the entire time-frequency grid. This arrangement avoids reserving dedicated pilot REs within the OFDM frame and can improve spectral efficiency \cite{spectral2021,spectral2023}. However, the inherent pilot-data coupling creates highly structured interference at each time-frequency resource element, significantly degrading the performance of traditional model-based receivers, especially in MIMO systems where multiple spatial data streams are heavily intermixed.

Recently, deep learning (DL)-based approaches have been proposed to mitigate the complex interference introduced by SIP \cite{interference2025,endtoend2022,learningaided2025,superimposed2025,deep2025}. For instance, the authors of \cite{endtoend2022} proposed an end-to-end (E2E) auto-encoder framework for SIP-based OFDM in single-input single-output (SISO) systems, where the pilot-data power allocation was jointly optimized with a \reviewtag{R2-10(b)}\replaced{convolutional neural network (CNN) receiver}{CNN-based receiver}. However, it was formulated and evaluated for SISO transmission and did not address multi-stream spatial interference. To address this limitation, the authors of \cite{learningaided2025} developed an iterative joint channel estimation, signal detection, and decoding (JCDD) receiver for MIMO SIP-OFDM systems, utilizing a CNN-based estimator. Similarly, the authors of \cite{superimposed2025} introduced an enhanced version of the DeepRx \cite{deeprx2021} architecture for a SIP-based OFDM system, which can accurately estimate the channel and reliably detect the transmitted data. Furthermore, a modular neural receiver based on interference cancellation principles was proposed in \cite{interference2025} to iteratively refine detection accuracy across data streams. More recently, attention-based neural receivers have organized embedded resource-element-wise features as sequences and employed self-attention to capture long-range dependencies over OFDM resource grids. In particular, the authors of \cite{deep2025} proposed a DL-based receiver named SANet, which leverages multi-head attention (MHA) to capture long-range dependencies across subcarriers and OFDM symbols, thereby improving resilience to inter-stream interference.

Taken together, existing SIP studies have established that superimposed pilots can reduce the overhead associated with dedicated pilot resources, and that neural receivers can mitigate the structured pilot-data interference introduced by SIP signaling. However, transmitter-side adaptation has remained limited. The E2E framework in \cite{endtoend2022} jointly optimizes pilot-power allocation and receiver processing but is developed for a SISO link, whereas the MIMO-oriented studies in \cite{learningaided2025,superimposed2025,interference2025,deep2025} retain a prescribed SIP configuration and focus primarily on receiver design. Moreover, the impact of channel time variation and the resulting precoding mismatch on multi-stream SIP detection has received limited attention, while the corresponding joint adaptation of SIP signaling and receiver processing remains largely unexplored. 

% \begin{table*}
%     \centering
%     \caption{Comparison of Related Works on SIP-based Receivers}
%     \label{tab:related_works}
%     \renewcommand{\arraystretch}{1.2}
%     \begin{tabular}{cccccc}
%         \toprule
%         Reference & Scenario & Backbone & \makecell{Receiver Architecture} & \makecell{SIP Configuration} & \makecell{Joint Tx-Rx Optimization} \\
%         \midrule
%         \cite{endtoend2022} & SISO & CNN & Integrated & Power Allocation Only & Yes \\
%         \cite{learningaided2025} & MIMO & CNN & Modular & Fixed & No \\
%         \cite{superimposed2025} & MIMO & CNN & Modular & Fixed & Yes \\
%         \cite{interference2025} & MIMO & CNN & Modular & Fixed & No \\
%         \cite{deep2025} & MIMO & Self-Attention & Integrated & Fixed & Yes \\
%         \textbf{Our work} & MIMO & \textbf{gMLP} & Integrated & \textbf{\makecell{Fully Adaptive\\(Pattern \& Power)}} & Yes \\
%         \bottomrule
%     \end{tabular}
% \end{table*}
% The key features of these related works are summarized in Table~\ref{tab:related_works}.

\subsection{Motivation and Contribution}

The limitations of prior works motivate the development of an E2E SIP-OFDM transceiver that jointly learns the transmitter-side SIP configuration and the receiver for reliable soft detection in high-mobility multi-stream MIMO links. The SIP configuration determines the distribution of pilot information and pilot-data interference over the time-frequency grid, whereas channel time variation and the resulting precoding mismatch affect the reliability and inter-stream coupling of the received observations across the frame. To account for these coupled effects, we jointly optimize the SIP configuration and receiver under a common E2E soft-detection objective. Specifically, the proposed transceiver learns the pilot phase pattern and pilot-data power allocation together with a structure-aware neural receiver. The contributions of this work are summarized as follows:
\begin{itemize}
    \item We develop an E2E SIP-OFDM transceiver for high-mobility multi-stream MIMO-OFDM links with channel-aging-induced precoding mismatch and inter-carrier interference (ICI). The transmitter-side SIP waveform and the neural receiver are jointly optimized under a common E2E soft-detection objective, while the receiver directly produces soft information without dedicated pilot resource elements or an explicit channel-estimation module.
    \item We design a learnable SIP-OFDM waveform with a trainable pilot phase pattern and pilot-data power allocation over the time-frequency grid. Compared with a fixed SIP configuration, the proposed waveform provides additional transmitter-side degrees of freedom and improves the resulting end-to-end detection performance.
    \item We design a structure-aware neural receiver based on a dual-axis time-frequency mixer (DATF-Mixer). The received SIP-OFDM observations and known pilots are mapped to a two-dimensional time-frequency token grid, where factorized token mixing is performed along the frequency and time axes. A signal-to-noise ratio (SNR) context encoder and an SNR-calibrated attention (SCA) block provide condition-aware token processing, while adaptive gating fuses the two axis-wise representations for soft \reviewtag{R2-10(b)}\replaced{log-likelihood ratio (LLR)}{LLR} estimation.
\end{itemize}

% The remainder of this paper is organized as follows: Section~\ref{sec:system_model} presents the high-mobility MIMO-OFDM system model and formulates the SIP-based transmission problem. Section~\ref{sec:proposed scheme} describes the proposed E2E SIP-OFDM transceiver, including the time-frequency token representation, the DATF-Mixer backbone, and the SNR context encoder. Section~\ref{sec:results} provides simulation results, including performance comparisons, generalization tests, learned waveform analysis, ablation studies, and computational complexity evaluation. Finally, Section~\ref{sec:conclusion} concludes this paper.

\textit{Notation:} Bold uppercase and lowercase letters denote matrices/tensors and vectors, respectively; $(\cdot)^\text{T}$ and $(\cdot)^\text{H}$ represent the transpose and Hermitian transpose, respectively; $j$ denotes the imaginary unit, $\mathbb{C}$ and $\mathbb{R}$ denote the sets of complex and real numbers, respectively. $\|\cdot\|$ denotes the Euclidean norm and $\mathbb{E}[\cdot]$ denotes the expectation operation. The operator $\odot$ denotes the Hadamard product. Finally, $\mathbf{1}$ denotes an all-one vector or tensor with appropriate dimensions. 

\section{System Model}
\label{sec:system_model}
% \begin{figure*}
%     \centering
%     \includegraphics[width=0.85\textwidth, keepaspectratio, trim= 3cm 1cm 3cm 0.4cm, clip]{fig/ULA.pdf}
%     \caption{Overall system architecture of the broadband hybrid massive MIMO multi-stream transmission.}
%     \label{fig:system_model_mimo}
% \end{figure*}
\begin{figure*}
    \centering
    \includegraphics[width=\textwidth, keepaspectratio, trim= 0.4cm 0.4cm 0.4cm 0.4cm, clip]{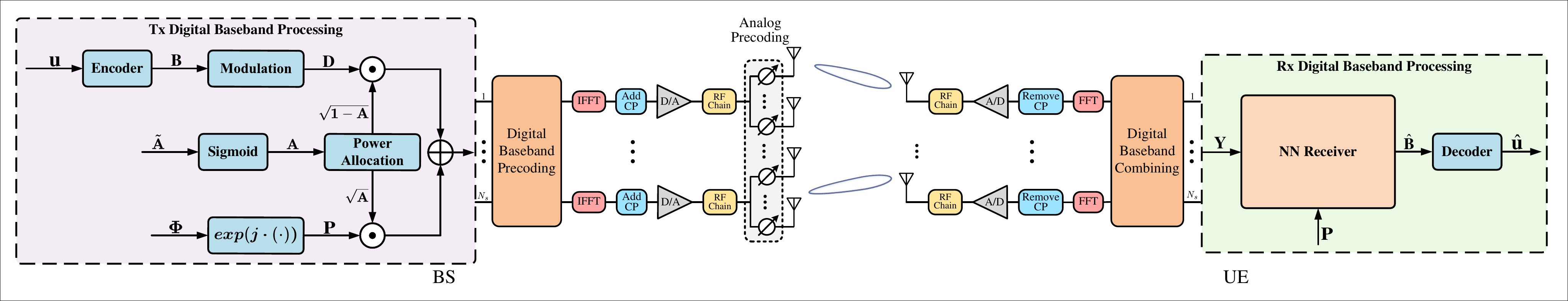}
    \caption{Overall architecture of the proposed SIP-OFDM transceiver, showing the physical transmission chain and the receiver-side E2E neural processing pipeline under a unified framework.}
    \label{fig:system_model_mimo}
\end{figure*}
In this paper, we consider a downlink MIMO system operating in high-mobility environments. The base station (BS) is equipped with a uniform linear array (ULA) of $N_{\text{BS}}$ antennas. A fully-connected hybrid precoding architecture~\cite{gao2023compressed} is adopted at the BS, comprising $N_{\text{RF}}$ radio frequency (RF) chains and $N_{\text{BS}}$ transmit antennas. The BS transmits $N_s$ data streams to the user equipment (UE), which employs a ULA of $N_{\text{UE}}$ antennas. At the UE side, a fully digital architecture is adopted; this is feasible as the number of receive antennas is typically small. The system utilizes cyclic prefix (CP)-OFDM, where a frame consists of $T$ consecutive OFDM symbols and $S$ subcarriers.

\reviewtag{R2-2}\replaced{We assume a CP longer than the maximum multipath delay to suppress inter-symbol interference (ISI). Each OFDM symbol can then be processed separately, while the channel coefficients remain correlated across symbols. Doppler-induced channel variation within the useful symbol interval breaks subcarrier orthogonality\textcolor{black}{~\cite{li2021cross}}, so ICI persists even with a sufficiently long CP.}{In the downlink transmission, with a sufficiently long CP, inter-symbol interference (ISI) is suppressed, allowing each received OFDM symbol to be considered separately, while the channel coefficients remain temporally correlated across symbols.} Therefore, after CP removal and the discrete Fourier transform (DFT) operation at the UE, the received signal vector $\mathbf{y}_{p,t} \in \mathbb{C}^{N_{s}\times 1}$ for the $p$-th received subcarrier and the $t$-th OFDM symbol can be expressed as
\begin{equation}
    \mathbf{y}_{p,t} = \sum_{q=1}^{S} \mathbf{W}_{\text{BB},p,t}^{\text{H}} \left( \mathbf{H}_{p,q,t} \mathbf{F}_{\text{RF},t} \mathbf{F}_{\text{BB},q,t} \mathbf{x}_{q,t} \right) + \tilde{\mathbf{n}}_{p,t},
    \label{eq:transmit}
\end{equation}
where $\mathbf{x}_{q,t} \in \mathbb{C}^{N_s \times 1}$ is the transmitted signal vector, $\tilde{\mathbf{n}}_{p,t} = \mathbf{W}_{\text{BB},p,t}^{\text H} \mathbf{n}_{p,t} \in \mathbb{C}^{N_s \times 1}$ is the effective noise vector, $\mathbf{n}_{p,t} \in \mathbb{C}^{N_{\text{UE}} \times 1}$ denotes the additive white Gaussian noise (AWGN) vector with zero mean and variance $\sigma^2$, $\mathbf{F}_{\text{BB},q,t} \in \mathbb{C}^{N_{\text{RF}} \times N_s}$ represents the digital baseband precoding matrix for the $q$-th subcarrier, $\mathbf{F}_{\text{RF},t} \in \mathbb{C}^{N_{\text{BS}} \times N_{\text{RF}}}$ represents the analog RF precoding matrix that is common to all subcarriers, and $\mathbf{W}_{\text{BB},p,t} \in \mathbb{C}^{N_{\text{UE}} \times N_s}$ is the digital baseband combining matrix at the UE. Finally, $\mathbf{H}_{p,q,t} \in \mathbb{C}^{N_{\text{UE}} \times N_{\text{BS}}}$ is the channel matrix from the $q$-th transmitted subcarrier to the $p$-th received subcarrier. \reviewtag{R2-3}\added{The indices $p$ and $q$ range over the same set of $S$ subcarriers. We use separate transmit and receive indices to account for Doppler-induced coupling between different subcarriers.}

Let us denote the effective channel matrix by $\mathbf{H}_{\text{eff},p,q,t} = \mathbf{W}_{\text{BB},p,t}^{\text H} \mathbf{H}_{p,q,t} \mathbf{F}_{\text{RF},t} \mathbf{F}_{\text{BB},q,t} \in \mathbb{C}^{N_s \times N_s}$. Thus, \eqref{eq:transmit} can be rewritten as
\begin{equation}
    \begin{aligned}
        \mathbf{y}_{p,t}
        &= \sum_{q=1}^{S} \mathbf{H}_{\text{eff},p,q,t} \mathbf{x}_{q,t} + \tilde{\mathbf{n}}_{p,t} \\
        &= \mathbf{H}_{\text{eff},p,p,t} \mathbf{x}_{p,t} + \sum_{q=1, q \neq p}^{S} \mathbf{H}_{\text{eff},p,q,t} \mathbf{x}_{q,t} + \tilde{\mathbf{n}}_{p,t}.
        \label{eq:received}
    \end{aligned} 
\end{equation}
In \eqref{eq:received}, the first term is the desired component on the $p$-th subcarrier, while the second term represents ICI. \reviewtag{R2-2}\replaced{The ICI term is independent of the noise power and can therefore affect detection at high SNR.}{In typical high-mobility scenarios, the dominant Doppler effect is the rapid symbol-to-symbol channel variation, whereas the intra-symbol ICI component is often much weaker.} 

From an implementation perspective, practical systems are constrained by CSI acquisition and feedback granularity, feedback delay, and computational complexity. As a result, full joint optimization over the coupled frequency-space channel is generally not adopted in real-time transceiver design. Following this engineering practice, we use a per-subcarrier precoder and combiner design based on the diagonal channel blocks $\mathbf{H}_{q,q,t}$, while the full model in \eqref{eq:received} is still retained for signal generation and performance evaluation.

% Meanwhile, assuming that perfect downlink CSI for the first OFDM symbol is available at the BS, we adopt the equal gain transmission (EGT) method \cite{equal2003} to design the analog precoding matrix $\mathbf{F}_{\text{RF},t}$, which must satisfy the constant modulus constraint, i.e., $|\mathbf{F}_{\text{RF},t}(i,j)| = 1, \forall i,j$. Subsequently, the digital baseband precoding matrix $\mathbf{F}_{\text{BB},q,t}$ at the BS and the combining matrix $\mathbf{W}_{\text{BB},p,t}$ at the UE are designed using singular value decomposition (SVD) and equal gain power allocation across data streams, respectively. Specifically, at the first OFDM symbol, the inter-stream interference is largely suppressed. However, in the mobile scenario, the channel exhibits not only frequency selectivity but also time selectivity. Since the precoding matrices are designed based on the CSI of the first symbol and applied throughout the entire frame, the time-varying nature of the channel leads to precoding mismatch, resulting in significant performance degradation.
To isolate the precoding mismatch caused by channel aging from that caused by CSI acquisition errors, we assume that perfect downlink CSI for the first OFDM symbol is available at the BS and UE. We follow the phase-only principle of equal gain transmission (EGT) \cite{equal2003} to design the analog precoding matrix $\mathbf{F}_{\mathrm{RF}}$, which satisfies the constant-modulus constraint, i.e., $|\mathbf{F}_{\mathrm{RF}}(i,j)|=1$, $\forall i,j$. In the considered system, the number of receive antennas and the number of RF chains are both equal to the number of data streams, i.e., $N_{\mathrm{UE}}=N_{\mathrm{RF}}=N_s$. For the $s$-th subcarrier, the effective channel after analog precoding at the first OFDM symbol \reviewtag{R2-10(b)}\replaced{has the following singular value decomposition (SVD)}{is decomposed as}
\begin{equation}
\mathbf H_{s,s,1}\mathbf F_{\mathrm{RF}}
=
\mathbf U_s\mathbf\Sigma_s\mathbf V_s^H.
\end{equation}
\reviewtag{R2-10(c)}\added{Here, $\mathbf{U}_s$ and $\mathbf{V}_s$ contain the left and right singular vectors, respectively, and $\boldsymbol{\Sigma}_s$ is the diagonal matrix of singular values.} The digital baseband precoder and combiner are then designed as
\begin{equation}
    \mathbf{F}_{\mathrm{BB},s}
    =
    \eta_s\mathbf{V}_{s}\boldsymbol{\Sigma}_{s}
        \left(
        \boldsymbol{\Sigma}_{s}^{2}
        +\lambda_{\mathrm{reg}}\mathbf{I}_{\added{N_s}}
        \right)^{-1},
\end{equation}
\begin{equation}
    \mathbf{W}_{\mathrm{BB},s}
    =
    \mathbf{U}_{s},
\end{equation}
\reviewtag{R2-10(c)}where \added{$\mathbf{I}_{N_s}$ is the $N_s\times N_s$ identity matrix,} $\lambda_{\mathrm{reg}}$ is a fixed regularization factor used to prevent excessive amplification of weak singular modes, and $\eta_s$ is selected such that $\|\mathbf{F}_{\mathrm{RF}}\mathbf{F}_{\mathrm{BB},s}\|_{\mathrm{F}}^{2}=1$. Consequently, at the first OFDM symbol, the inter-stream interference is largely suppressed. However, in the mobile scenario, the channel exhibits not only frequency selectivity but also time selectivity. Since the precoder and combiner are designed based on the CSI of the first symbol and applied throughout the entire frame, the time-varying nature of the channel leads to an increasing mismatch between the fixed transceiver processing and the instantaneous channel, resulting in significant performance degradation. Accordingly, $\mathbf F_{\mathrm{RF},t}=\mathbf F_{\mathrm{RF}}$, $\mathbf F_{\mathrm{BB},q,t}=\mathbf F_{\mathrm{BB},q}$, and $\mathbf W_{\mathrm{BB},p,t}=\mathbf W_{\mathrm{BB},p}$ for all $t$.

\reviewtag{R2-4}\replaced{We adopt a clustered doubly selective channel model with $L_p$ clusters and $N_{\mathrm{ray}}$ rays per cluster. Within an OFDM symbol, the Doppler shift of a ray induces a time-varying phase in the received signal~\cite{linnartz2000ofdmdoppler,onen2010mimoofdmdoppler,shaw2025ofdmdoppler}.}{To characterize channel variations within one frame, we adopt a clustered doubly selective channel model with $L_p$ clusters and $N_{\mathrm{ray}}$ rays per cluster.} Let $m$ and $k$ denote the received and transmitted time-domain sample indices, respectively, within one OFDM symbol. \reviewtag{R2-10(a)}Under CP-OFDM, the corresponding intra-symbol channel interaction is circular, and we define
\begin{equation}
    \added{\delta_{m,k}} \triangleq (m-k)\bmod S.
\end{equation}
Then, the corresponding time-domain MIMO channel matrix for the $t$-th OFDM symbol is
\begin{equation}
    \begin{aligned}
        \mathbf{H}^{\text{time}}_{m,k,t}
        &= \sum_{l=1}^{L_p}
        \sum_{n=1}^{N_{\mathrm{ray}}}
        \sqrt{\frac{\beta_l}{N_{\mathrm{ray}}}}
        % &= \sqrt{\frac{1}{L_pN_{\mathrm{ray}}}} \sum_{l=1}^{L_p} \sum_{n=1}^{N_{\mathrm{ray}}}
        \alpha_{l,n}
        e^{j2\pi f_{l,n}[(m-1)T_s+(t-1)T_{\text{sym}}]} \\
        &\quad \times g\!\left(\added{\delta_{m,k}}T_s-\tau_{l,n}\right)
        \mathbf{a}_{\mathrm{UE}}(\theta_{l,n}) \mathbf{a}_{\mathrm{BS}}^{H}(\phi_{l,n}),
    \end{aligned}
    \label{eq:channel}
\end{equation}
where $\beta_l$ denotes the normalized power of the $l$-th cluster specified by the adopted clustered delay line (CDL) power delay profile, with $\sum_{l=1}^{L_p}\beta_l=1$. For the $n$-th ray in the $l$-th cluster, $\alpha_{l,n}$, $\tau_{l,n}$, and $f_{l,n}$ denote the \added{complex gain, }delay, and Doppler shift, respectively, with $\alpha_{l,n} \sim \mathcal{CN}(0,1)$. Moreover, $T_s$ is the sampling interval, $T_{\text{sym}}$ is the OFDM symbol duration including the CP, and $g(\cdot)$ denotes the equivalent pulse-shaping response evaluated at the corresponding delay offset; $\mathbf{a}_{\mathrm{UE}}(\theta_{l,n}) \in \mathbb{C}^{N_{\text{UE}} \times 1}$ and $\mathbf{a}_{\mathrm{BS}}(\phi_{l,n}) \in \mathbb{C}^{N_{\text{BS}} \times 1}$ are the array steering vectors corresponding to the angle of arrival (AoA) $\theta_{l,n}$ at the UE and the angle of departure (AoD) $\phi_{l,n}$ at the BS, respectively. Assuming a ULA configuration with antenna spacing $d_a$, the steering vector $\mathbf{a}_{N_a}(\vartheta) \in \mathbb{C}^{N_a \times 1}$ for an $N_a$-element array and direction $\vartheta$ can be expressed as
\begin{multline}
    \mathbf{a}_{N_a}(\vartheta) = \frac{1}{\sqrt{N_a}} \bigg[ 1, e^{-j \frac{2\pi d_a}{\lambda_c} \sin(\vartheta)}, \dots,\\
     e^{-j \frac{2\pi d_a}{\lambda_c} (N_a-2) \sin(\vartheta)}, e^{-j \frac{2\pi d_a}{\lambda_c} (N_a-1) \sin(\vartheta)} \bigg]^\text{T},
\end{multline}
where $\lambda_c$ is the carrier wavelength. Accordingly, \(\mathbf a_{\mathrm{UE}}(\theta_{l,n}) \triangleq \mathbf a_{N_{\mathrm{UE}}}(\theta_{l,n})\) and \(\mathbf a_{\mathrm{BS}}(\phi_{l,n}) \triangleq \mathbf a_{N_{\mathrm{BS}}}(\phi_{l,n})\). In this work, we set $d_a = \lambda_c/2$ to avoid spatial aliasing. Since the BS and the UE are each equipped with a ULA, the steering vectors $\mathbf{a}_{\mathrm{UE}}(\theta_{l,n})$ and $\mathbf{a}_{\mathrm{BS}}(\phi_{l,n})$ can both be expressed using the aforementioned formula. For a ULA geometry, the Doppler shift of each ray is modeled as
\begin{equation}
    f_{l,n} = \frac{v f_c}{c} \cos(\phi_v - \theta_{l,n}),
\end{equation}
where $v$ is the relative velocity between the BS and the UE, $f_c$ is the carrier frequency, $c$ is the speed of light, and $\phi_v$ is the direction of motion.

\ifshowchanges
\reviewtag{R2-5}\deleted{Applying OFDM demodulation (CP removal and DFT) maps the time-domain channel $\mathbf{H}^{\text{time}}_{m,k,t}$ to the frequency-domain coupling channel $\mathbf{H}_{p,q,t}$ in \eqref{eq:transmit} and \eqref{eq:received}.}\par
\fi
\begingroup
\ifshowchanges\color{red}\fi
\reviewtag{R2-10(c)}For OFDM symbol $t$, the precoded signal on transmit subcarrier $q$ is $\mathbf{s}_{q,t}=\mathbf{F}_{\mathrm{RF},t}\mathbf{F}_{\mathrm{BB},q,t}\mathbf{x}_{q,t}$. The unitary inverse DFT (IDFT) and the time-domain input--output relation after CP removal are given by
\begin{subequations}
\begin{align}
    \mathbf{s}^{\text{time}}_{k,t}
    &= \frac{1}{\sqrt{S}}\sum_{q=1}^{S}
    \mathbf{s}_{q,t}e^{j\frac{2\pi}{S}(q-1)(k-1)},\label{eq:ofdm_transmit_idft}\\
    \mathbf{r}^{\text{time}}_{m,t}
    &= \sum_{k=1}^{S}\mathbf{H}^{\text{time}}_{m,k,t}
    \mathbf{s}^{\text{time}}_{k,t},\label{eq:time_receive_samples}
\end{align}
where $\mathbf{s}^{\text{time}}_{k,t}$ and $\mathbf{r}^{\text{time}}_{m,t}$ are the transmit and noise-free receive sample vectors, respectively. Substituting \eqref{eq:ofdm_transmit_idft} into \eqref{eq:time_receive_samples} and applying the unitary DFT give the frequency-domain relation
\begin{equation}
    \begin{aligned}
        \mathbf{r}_{p,t}
        &= \frac{1}{\sqrt{S}}\sum_{m=1}^{S}
        \mathbf{r}^{\text{time}}_{m,t}e^{-j\frac{2\pi}{S}(p-1)(m-1)}\\
        &= \sum_{q=1}^{S}\mathbf{H}_{p,q,t}\mathbf{s}_{q,t},
    \end{aligned}
    \label{eq:ofdm_receive_dft}
\end{equation}
where $\mathbf{r}_{p,t}$ is the noise-free receive vector on subcarrier $p$ of OFDM symbol $t$ before digital combining. The frequency-domain channel block in \eqref{eq:transmit} is therefore given by
\begin{equation}
    \begin{aligned}
        \mathbf{H}_{p,q,t}
        &= \frac{1}{S}\sum_{m=1}^{S}\sum_{k=1}^{S}
        \mathbf{H}^{\text{time}}_{m,k,t}\\
        &\quad \times e^{-j\frac{2\pi}{S}[(p-1)(m-1)-(q-1)(k-1)]}.
    \end{aligned}
    \label{eq:freq_coupling}
\end{equation}
\end{subequations}
\par
\endgroup

\reviewtag{R2-6}\begingroup
\ifshowchanges\color{red}\fi
With superimposed pilots, increasing the pilot power strengthens the pilot reference and leaves less power for data transmission. To account for this trade-off in soft detection, we jointly optimize the pilot tensor $\mathbf{P}\in\mathbb{C}^{S\times T\times N_s}$, the power allocation tensor $\mathbf{A}$, and the receiver parameters $\Theta$ based on the following optimization problem
\begin{equation}
    \begin{aligned}
        \min_{\mathbf{P},\,\mathbf{A},\,\Theta}\quad
        &\mathbb{E}\!\left[\mathcal{L}_{\mathrm{BCE}}(\mathbf{B},\hat{\mathbf{B}})\right]\\
        \text{s.t.}\quad & \lvert\mathbf{P}\rvert=\mathbf{1},\\
        & \mathbf{A}\in[0,1]^{S\times T\times N_s},
    \end{aligned}
    \label{eq:joint_sip_design}
\end{equation}
\reviewtag{R2-10(c)}where $\lvert\mathbf{P}\rvert$ denotes the element-wise magnitude of $\mathbf{P}$, $\mathcal{L}_{\mathrm{BCE}}$ is the binary cross-entropy (BCE) loss, $\mathbf{B}\in\{0,1\}^{S\times T\times N_s\times N_b}$ is the coded-bit tensor, and $\hat{\mathbf{B}}\in\mathbb{R}^{S\times T\times N_s\times N_b}$ is the corresponding predicted LLR tensor. Here, $N_b$ denotes the number of bits per modulation symbol.
\par
\endgroup

\section{Proposed Scheme}
\label{sec:proposed scheme}
% In this section, we present the proposed time-frequency token-aware E2E SIP-OFDM transceiver. We first describe the overall E2E architecture that jointly optimizes the transmitter and receiver. We then detail the learned SIP waveform construction at the transmitter. Finally, we present the physics-aware neural receiver, which embeds the received time-frequency resource grid into token representations and processes them using the DATF-Mixer backbone and the SCA block.
\subsection{Overall Architecture of Proposed Transceiver}
% \begin{figure*}[htbp]
%     \centering
%     \includegraphics[width=0.85\textwidth, keepaspectratio, trim= 0.4cm 0.4cm 0.4cm 0.4cm, clip]{fig/system_model.pdf}
%     \caption{E2E learning-based MIMO-OFDM system with SIP.}
%     \label{fig:system_model}
% \end{figure*}

The E2E learning approach for communication systems treats the transmitter and receiver as a single auto-encoder system \cite{introduction2017}, where the primary objective is to recover the transmitted information bits directly from the received signals. As illustrated in Fig.~\ref{fig:system_model_mimo}, the proposed framework jointly optimizes the SIP waveform generation at the transmitter and the neural network receiver.

\reviewtag{R2-10(c)}At the transmitter side, a sequence of information bits $\mathbf{u} \in \{0,1\}^{K}$ is first encoded by a channel encoder into a coded bit sequence $\mathbf{c} \in \{0,1\}^{N_c}$\added{, where $K$ and $N_c$ are the numbers of information bits and coded bits per frame, respectively}. \deleted{These coded bits are then mapped to a tensor $\mathbf{B} \in \{0,1\}^{S \times T \times N_s \times N_b}$, where $N_b$ denotes the number of bits per modulation symbol.} \added{These coded bits are then mapped to $\mathbf{B}$.} Subsequently, $\mathbf{B}$ is modulated into the data symbol tensor $\mathbf{D} \in \mathbb{C}^{S \times T \times N_s}$. The transmitted signal vector $\mathbf{x}_{s,t}$ for the $s$-th subcarrier and $t$-th OFDM symbol can be formulated as
\begin{equation}
    \mathbf{x}_{s,t} = \sqrt{\mathbf{1}-\mathbf{a}_{s,t}} \odot \mathbf{d}_{s,t} + \sqrt{\mathbf{a}_{s,t}} \odot \mathbf{p}_{s,t},
    \label{eq:sip}
\end{equation}
\reviewtag{R2-10(a)}where $\mathbf{d}_{s,t} \in \mathbb{C}^{N_s \times 1}$ corresponds to the data vector for the $s$-th subcarrier and $t$-th symbol of $\mathbf{D}$, $\mathbf{p}_{s,t} \in \mathbb{C}^{N_s \times 1}$ is the pilot vector, and $\mathbf{a}_{s,t} \in [0,1]^{N_s \times 1}$ represents the power allocation vector. Let $\kappa \in \{1,\ldots,N_s\}$ denote the spatial-stream index, and let $\added{[\mathbf{d}_{s,t}]_\kappa}$ and $\added{[\mathbf{p}_{s,t}]_\kappa}$ denote the $\kappa$-th entries of $\mathbf{d}_{s,t}$ and $\mathbf{p}_{s,t}$, respectively. We normalize the energy such that $\mathbb{E}[|\added{[\mathbf{d}_{s,t}]_\kappa}|^2]=1$ and $|\added{[\mathbf{p}_{s,t}]_\kappa}|^2=1$. Equation \eqref{eq:sip} can be expressed in tensor form as
\begin{equation}
    \mathbf{X} = \sqrt{\mathbf{1}-\mathbf{A}} \odot \mathbf{D} + \sqrt{\mathbf{A}} \odot \mathbf{P},
    \label{eq:sip_tensor}
\end{equation}
\reviewtag{R2-6}\replaced{where $\mathbf{X} \in \mathbb{C}^{S \times T \times N_s}$ denotes the transmitted signal tensor.}{where $\mathbf{X} \in \mathbb{C}^{S \times T \times N_s}$, $\mathbf{A} \in [0,1]^{S \times T \times N_s}$, and $\mathbf{P} \in \mathbb{C}^{S \times T \times N_s}$ denote the transmitted signal tensor, power allocation tensor, and pilot tensor, respectively, which are constructed by stacking the corresponding vectors along the subcarrier and OFDM symbol dimensions.} \reviewtag{R2-7} \added{The tensors are formed by stacking the corresponding vectors along the subcarrier and OFDM-symbol dimensions, such that}
\begin{equation*}
    \added{[\mathbf{X}]_{s,t,:}=\mathbf{x}_{s,t},\quad [\mathbf{A}]_{s,t,:}=\mathbf{a}_{s,t},\quad [\mathbf{P}]_{s,t,:}=\mathbf{p}_{s,t}.}
\end{equation*}

After passing through the doubly selective fading channel described in Section~\ref{sec:system_model}, the signal is received at the UE. Let $\mathbf{Y} \in \mathbb{C}^{S \times T \times N_s}$ denote the tensor of received signals accumulated over all subcarriers and OFDM symbols. The neural receiver $f(\cdot)$ concatenates $\mathbf{Y}$ with the known pilot tensor $\mathbf{P}$, maps the resulting observations to a time-frequency feature grid where each token corresponds to one \reviewtag{R2-10(b)}\replaced{RE}{resource element (RE)}, and outputs the \replaced{LLRs}{log-likelihood ratios (LLRs)} of the transmitted bits. The process is expressed as
\begin{equation}
    \hat{\mathbf{B}} = f(\mathbf{Y},\mathbf{P},\mathrm{SNR}_{\mathrm{dB}}; \Theta),
    \label{eq:receiver}
\end{equation}
\ifshowchanges\reviewtag{R2-10(c)}\deleted{where $\hat{\mathbf{B}}\in\mathbb{R}^{S\times T\times N_s\times N_b}$ represents the predicted LLR tensor corresponding to the bits in $\mathbf{B}$, and $\Theta$ denotes the set of learnable parameters.}\par\fi
The receiver is assumed to have knowledge of the SNR, expressed in dB as
\begin{equation}
    \mathrm{SNR}_{\mathrm{dB}}
    =
    10\log_{10}\left(\frac{P_s}{\sigma^2}\right),
\end{equation}
where $P_s$ denotes the average received signal power and $\sigma^2$ is the noise variance. Finally, $\hat{\mathbf{B}}$ is reshaped and fed into the channel decoder to recover the estimated information bits $\hat{\mathbf{u}}$. The bit recovery process is formulated as a binary classification problem. Since the channel decoding operation is non-differentiable, the optimization is performed on the coded bits. \reviewtag{R2-6}\deleted{We employ the binary cross-entropy (BCE) loss as the primary objective.} For each transmission frame, let $\mathbf{b}=\operatorname{vec}(\mathbf{B})$ and $\hat{\mathbf{b}}=\operatorname{vec}(\hat{\mathbf{B}})$ denote the vectorized coded-bit and predicted LLR vectors, respectively, each containing $N_{\mathrm{total}}=STN_sN_b$ elements. The vectorization follows the fixed bit ordering used for bit mapping and channel decoding.
\begin{multline}
    \mathcal{L}_\text{BCE} = -\frac{1}{N_{\text{total}}} \sum_{i=1}^{N_{\text{total}}} \bigg[ b_i \log(\sigma(\hat{b}_i))\\
     + (1-b_i) \log(1-\sigma(\hat{b}_i)) \bigg],
    \label{eq:loss_bce}
\end{multline}
where $b_i$ and $\hat{b}_i$ are the $i$-th elements of the vectorized coded-bit and predicted LLR vectors, respectively. Also, $\sigma(\cdot)$ denotes the sigmoid function, which maps the output to the interval $[0, 1]$ to facilitate the BCE loss computation. During the inference phase, the predicted LLR values $\hat{\mathbf{B}}$ are directly fed into the channel decoder to recover the information bits.

\subsection{SIP-based Waveform at the Transmitter}
\label{sec:transmitter_design}
\reviewtag{R2-6}\replaced{To satisfy the constraints in \eqref{eq:joint_sip_design} during training, we parameterize the power allocation tensor $\mathbf{A}$ and the pilot tensor $\mathbf{P}$ as follows.}{At the transmitter side, we construct the learned SIP-OFDM waveform by superimposing pilot signals onto data symbols as described in \eqref{eq:sip_tensor}, where both the pilot tensor $\mathbf{P}$ and the power allocation tensor $\mathbf{A}$ are jointly optimized within the E2E learning framework. The SIP scheme imposes two constraints: the pilots should satisfy the constant-modulus property, i.e., $|p_{s,t,\kappa}|^2=1$, $\forall s,t,\kappa$, and the power allocation coefficients should remain within $[0,1]$, i.e., $\mathbf{a}_{s,t} \in [0,1]^{N_s \times 1}$. Directly optimizing such constrained variables with standard gradient descent is inconvenient.} \reviewtag{R2-6}\replaced{We obtain the power allocation tensor $\mathbf{A}$ by applying the sigmoid function element-wise to $\tilde{\mathbf{A}}\in\mathbb{R}^{S\times T\times N_s}$.}{We therefore adopt a re-parameterization strategy by introducing an unconstrained learnable tensor $\tilde{\mathbf{A}} \in \mathbb{R}^{S \times T \times N_s}$ and mapping each of its entries to the feasible interval through an element-wise sigmoid function:}
\begin{equation}
    a_{s,t,\kappa} = \sigma(\tilde{a}_{s,t,\kappa})
    = \frac{1}{1 + e^{-\tilde{a}_{s,t,\kappa}}}
    \quad \forall s,t,\kappa,
\end{equation}
\reviewtag{R2-10(c)}\added{where $a_{s,t,\kappa}$ is the pilot power fraction and $\tilde{a}_{s,t,\kappa}$ is the corresponding unconstrained trainable parameter.} This mapping ensures that the learned power allocation coefficients remain within $[0,1]$. Therefore, the E2E training process determines both the pilot-data power trade-off and the temporal distribution of pilot power directly from the BCE loss.

\reviewtag{R2-6}\replaced{We obtain the unit-modulus pilot tensor $\mathbf{P}$ by mapping each entry of $\bm{\Phi}\in\mathbb{R}^{S\times T\times N_s}$ to the unit circle.}{Regarding the constant modulus constraint of pilot tensor $\mathbf{P}$, we parameterize it via an unconstrained trainable phase tensor $\bm{\Phi} \in \mathbb{R}^{S \times T \times N_s}$}
\begin{equation}
    \mathbf{P} = e^{j\bm{\Phi}} = \cos(\bm{\Phi}) + j\sin(\bm{\Phi}).
\end{equation}
This formulation ensures that the SIP constraints are intrinsically satisfied. Consequently, the parameters $\bm{\Phi}$ and $\tilde{\mathbf{A}}$ can be jointly optimized via backpropagation. In contrast to traditional OFDM waveforms that treat pilots as fixed overhead, the proposed waveform learns a channel-distribution-aware pilot phase pattern and pilot-data power split through E2E optimization.

Note that pilot tensor $\mathbf{P}$ and power-allocation tensor $\mathbf{A}$ are optimized offline and then fixed during inference. They are assumed to be known at both transmitter and receiver as a predefined SIP waveform configuration.

\subsection{Structure-Aware Neural Network Receiver}
\begin{figure}
    \centering
    \includegraphics[width=\columnwidth, keepaspectratio, trim= 0.4cm 0.4cm 0.4cm 0.4cm, clip]{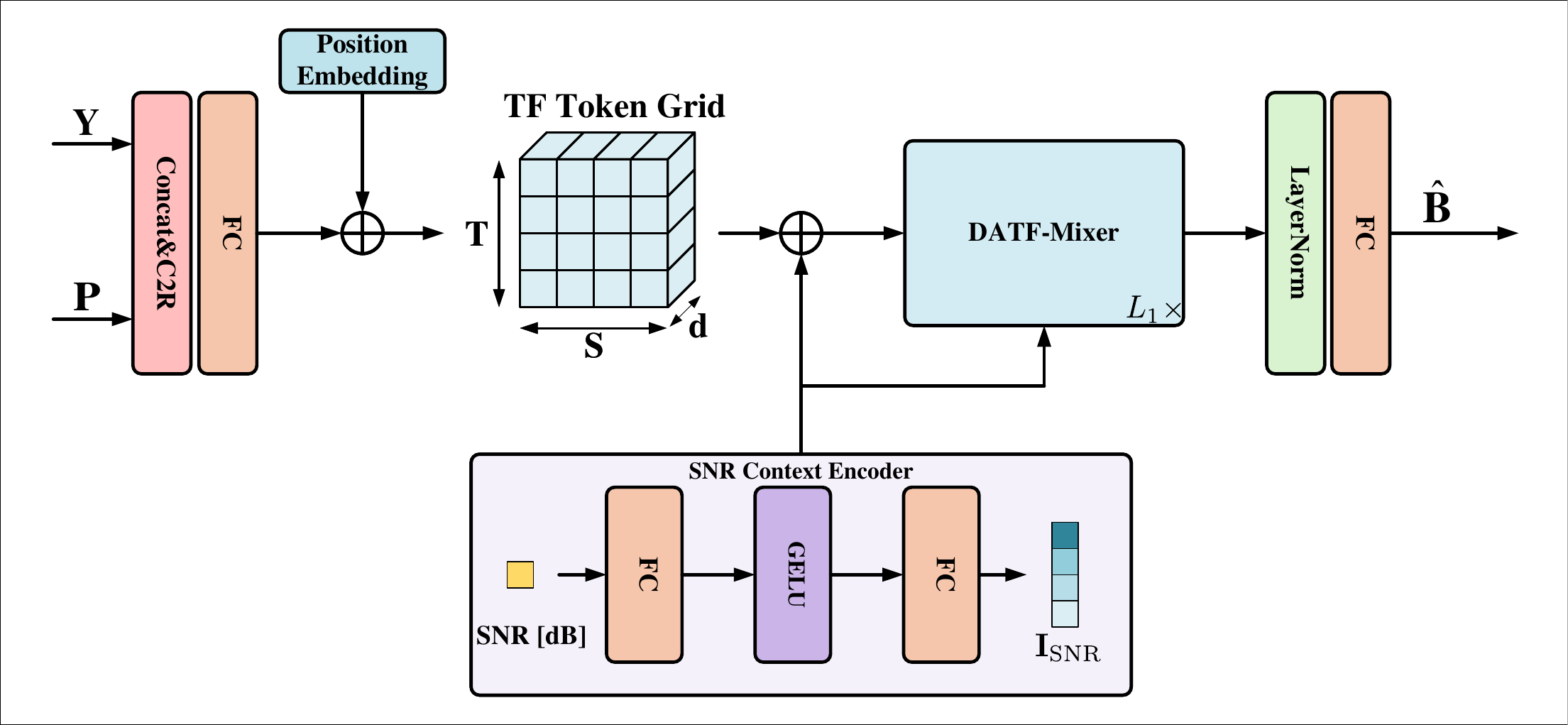}
    \caption{Architecture of the proposed neural receiver. The received SIP-OFDM observations and known pilots are projected into RE-wise embeddings and arranged as a time-frequency token grid. Positional information is incorporated during token construction, while the SNR context conditions both the initial token grid and the subsequent DATF-Mixer blocks.}
    \label{fig:jfenet}
\end{figure}

As shown in Fig.~\ref{fig:jfenet}, the received signal tensor $\mathbf{Y}$ is first concatenated with the superimposed pilot $\mathbf{P}$ along the last dimension to obtain a complex-valued tensor $\tilde{\mathbf{Z}} \in \mathbb{C}^{S \times T \times 2N_s}$. Subsequently, a complex-to-real ($\mathbb{C}2\mathbb{R}$) conversion layer is applied to transform $\tilde{\mathbf{Z}}$ into a real-valued tensor $\bar{\mathbf{Z}} \in \mathbb{R}^{S \times T \times 4N_s}$ by concatenating the real and imaginary components along the last dimension
\begin{equation}
    \left\{
    \begin{aligned}
        & [\bar{\mathbf{Z}}]_{:, :, 1:2N_s} = \text{Re}\{\tilde{\mathbf{Z}}\},\\
        & [\bar{\mathbf{Z}}]_{:, :, 2N_s+1:4N_s} = \text{Im}\{\tilde{\mathbf{Z}}\}.
    \end{aligned}
    \right.
\end{equation}
Local regions of grid-structured inputs can be embedded as tokens for neural processing~\cite{qiao2025tokencom}. \reviewtag{R2-10(c)}\added{Let $d$ denote the token feature dimension.} The tensor $\bar{\mathbf{Z}}$ is then mapped to a latent representation in $\mathbb{R}^{S \times T \times d}$ through a linear projection, after which a learnable positional embedding is added to preserve the subcarrier and OFDM-symbol indices. The resulting $d$-dimensional latent vector at the $(s,t)$-th resource element is referred to as its time-frequency token. Thus, each initial token encodes the local received SIP-OFDM observation, the associated pilot information, and its position within the OFDM resource grid. \reviewtag{R2-1}\added{In particular, the OFDM-symbol index provides a cue for learning how precoding mismatch evolves within a frame for a fixed precoder.} To make the receiver explicitly aware of the operating channel condition, the SNR defined above is encoded into a $d$-dimensional context vector $\mathbf{I}_{\mathrm{SNR}}$:
\begin{align}
    \mathbf{I}_{\text{SNR}}^{(1)} &= \operatorname{GELU}(\mathbf{w}^{(1)} \mathrm{SNR}_{\mathrm{dB}} + \mathbf{b}^{(1)}), \\
    \mathbf{I}_{\text{SNR}} &= \mathbf{w}^{(2)} \cdot \mathbf{I}_{\text{SNR}}^{(1)} + \mathbf{b}^{(2)},
\end{align}
where $\operatorname{GELU}$ denotes the Gaussian error linear unit (GELU) activation function, $\mathbf{w}^{(1)} \in \mathbb{R}^{d' \times 1}$, $\mathbf{b}^{(1)} \in \mathbb{R}^{d'}$, $\mathbf{w}^{(2)} \in \mathbb{R}^{d \times d'}$, and $\mathbf{b}^{(2)} \in \mathbb{R}^{d}$ are learnable parameters, while $d'$ denotes the hidden dimension of the SNR context encoder. The resulting context vector is broadcast and added to the initial token embeddings. It is also supplied to each DATF-Mixer block described in Section \ref{sec:DATF}, enabling SNR-conditioned processing throughout the receiver. After $L_1$ cascaded DATF-Mixer blocks contextualize the token representations, a layer-normalization (LN) layer and a fully connected (FC) layer map the resulting features to the output LLR tensor $\hat{\mathbf{B}}$. By incorporating the SNR context, the receiver can adapt its processing strategy to the channel conditions, thereby enhancing robustness across a wide range of SNR scenarios.

\subsection{Dual-Axis Time-Frequency Token Mixing}
\label{sec:DATF}
\begin{figure*}
    \centering
    \includegraphics[width=\textwidth, keepaspectratio, trim= 0.4cm 1cm 0.4cm 0.4cm, clip]{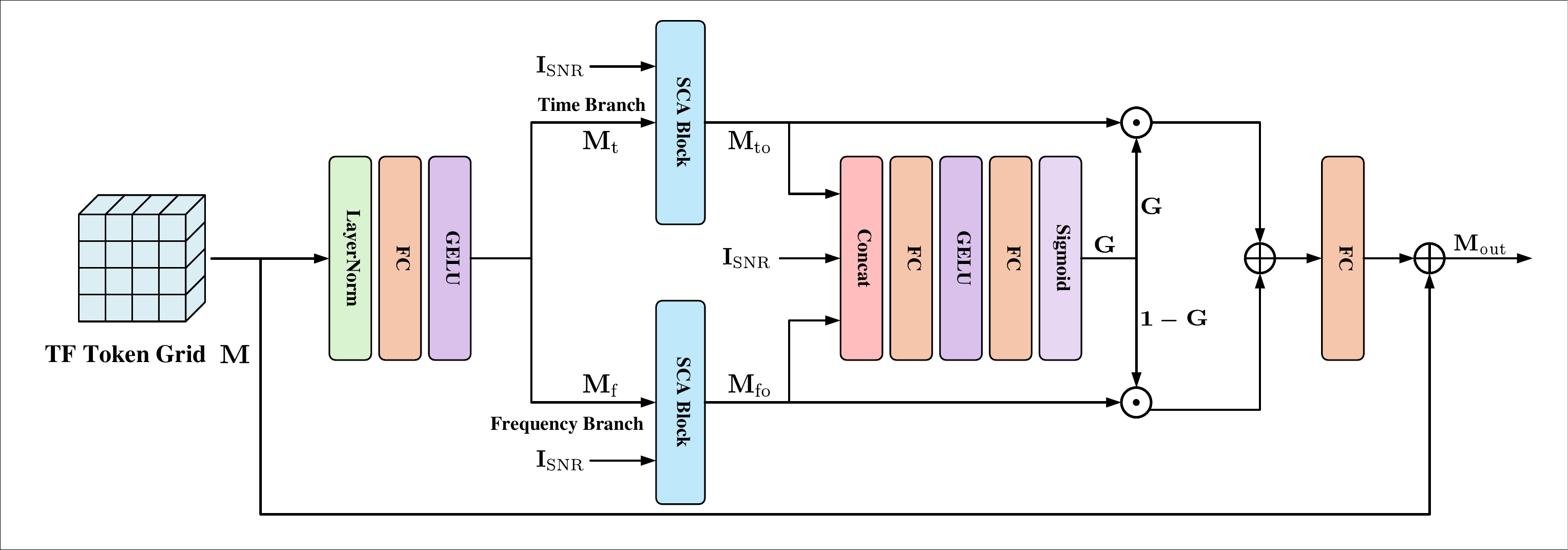}
    \caption{Architecture of the proposed DATF-Mixer. The input
time-frequency token grid $\mathbf{M}$ is processed separately along
the frequency and time axes, and the resulting contextualized
representations are adaptively fused.}
    \label{fig:tf_gmlp}
\end{figure*}

The received tensor $\mathbf{Y}$ exhibits a coupled three-domain structure across the time, frequency, and spatial-stream dimensions. Along the time dimension, Doppler-driven channel evolution causes CSI aging and the resulting precoding mismatch, making the effective inter-stream interference vary across OFDM symbols. Along the frequency dimension, finite delay spread and common multipath components induce correlated effective channel responses across subcarriers, while channel time variation can further introduce \reviewtag{R2-10(b)}\replaced{ICI}{inter-carrier interference (ICI)}. Along the spatial-stream dimension, independently transmitted data streams are mixed by the effective channel, and precoding mismatch further increases the residual inter-stream interference. The known SIP pilots provide stream-dependent references for disentangling inter-stream data interference, inter-stream pilot interference, and pilot-data interference. Thus, the temporal and frequency dependencies are primarily induced by the doubly selective channel, whereas stream-wise separation depends jointly on the effective spatial channel and the known SIP signal structure. 

Based on this structure, the DATF-Mixer processes the token grid separately along the frequency and time axes, while retaining the stream-wise and pilot-related information in the token features. Let $\mathbf{M}\in\mathbb{R}^{S\times T\times d}$ denote the time-frequency token grid, where $\mathbf{M}_{s,t,:}$ is the token associated with the $(s,t)$-th resource element. As illustrated in Fig.~\ref{fig:tf_gmlp}, $\mathbf{M}$ is first normalized and projected by a dense block composed of an LN layer, an FC layer, and a GELU activation. The projected feature tensor is then routed to two axial branches, which model subcarrier-wise and OFDM-symbol-wise dependencies, respectively.

In the frequency branch, the projected feature tensor is reshaped into frequency-axis token sequences. In particular, $\mathbf{M}_{\text{f},t}\in\mathbb{R}^{S\times d}$ represents the sequence of the $S$ subcarrier tokens within the $t$-th OFDM symbol, where $1\le t\le T$. Note that $\mathbf{M}_{\text{f}}\in\mathbb{R}^{S\times T\times d}$ collects the frequency-domain features $\mathbf{M}_{\text{f},t}$ across all OFDM symbols. \reviewtag{R2-8}\replaced{These sequences are then processed by the proposed SCA block, which consists of a variant of standard MHA with SNR-dependent logit weighting followed by a feedforward network (FFN). The block performs frequency-axis token mixing to model global correlations among subcarrier tokens.}{These sequences are then processed by the proposed SCA block, a tailored variant of standard MHA equipped with the SNR-calibrated logit-weighting mechanism, which performs frequency-axis token mixing to model global correlations among subcarrier tokens.} Conversely, the time branch reshapes the projected feature tensor into time-axis token sequences. The representation $\mathbf{M}_{\text{t},s}\in\mathbb{R}^{T\times d}$ corresponds to the sequence of the $T$ OFDM-symbol tokens associated with the $s$-th subcarrier, where $1\le s\le S$, and $\mathbf{M}_{\text{t}}\in\mathbb{R}^{S\times T\times d}$ collects the time-domain features $\mathbf{M}_{\text{t},s}$ across all subcarriers. A parallel SCA block performs time-axis token mixing within each
sequence to capture mobility-induced temporal variations. By factorizing interactions along the two physical axes, the DATF-Mixer exploits the intrinsic structure of the OFDM resource grid without performing global attention over all $ST$ tokens.

\begin{figure}
    \centering
    \ifdefined\singlecolumnversion
    \includegraphics[width=0.85\columnwidth, height=0.72\textheight, keepaspectratio, trim= 0.4cm 0.4cm 0.4cm 5cm, clip]{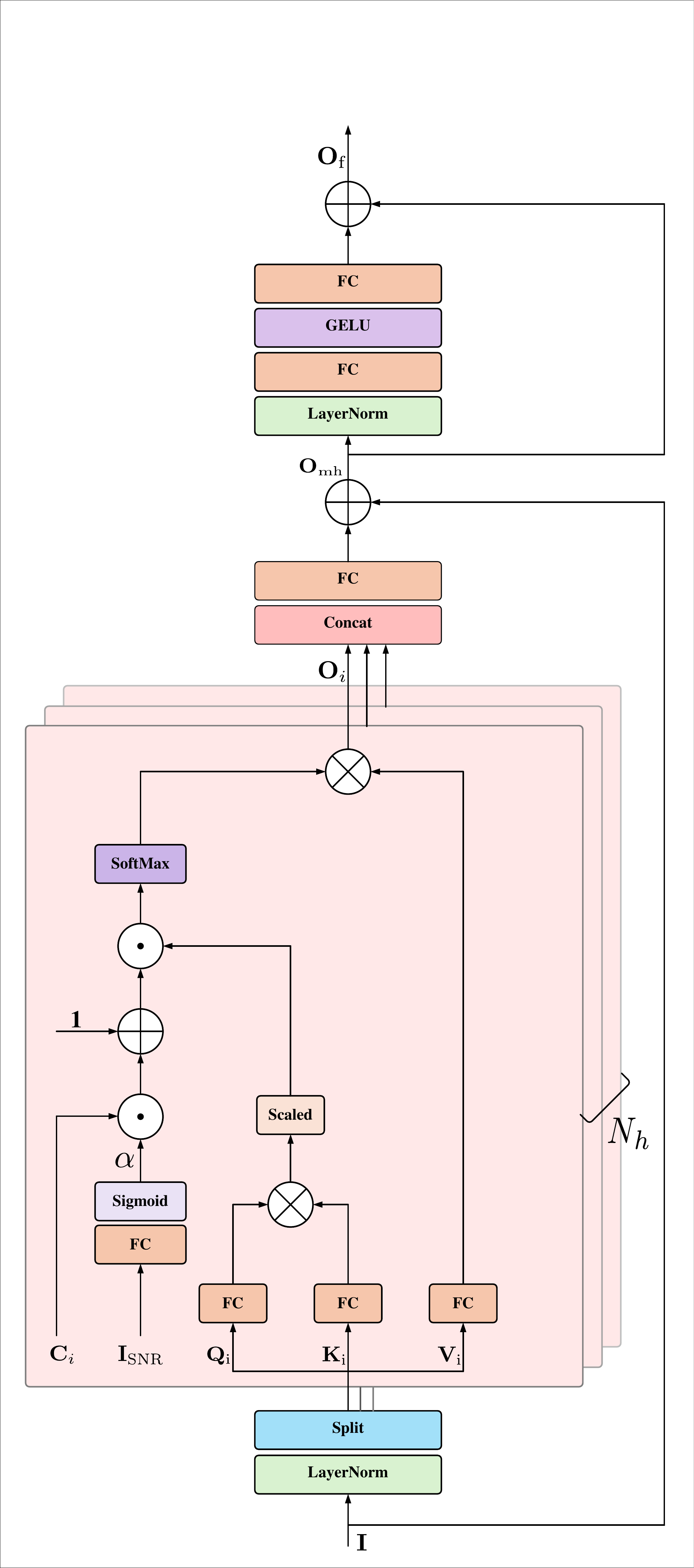}
    \else
    \includegraphics[width=0.85\columnwidth, keepaspectratio, trim= 0.4cm 0.4cm 0.4cm 5cm, clip]{fig/backbone1.pdf}
    \fi
    \caption{The architecture of the proposed SCA block.}
    \label{fig:gmlp}
\end{figure}

For notational brevity, we describe the SCA operation for a single token sequence $\mathbf{I}\in\mathbb{R}^{L\times d}$, where $L$ denotes the number of tokens along the corresponding physical axis, i.e., $L=S$ for the frequency branch and $L=T$ for the time branch. As shown in Fig.~\ref{fig:gmlp}, the input $\mathbf{I}$ is passed through an LN layer and linearly transformed to obtain the query, key, and value matrices for each attention head, denoted by $\mathbf{Q}_i$, $\mathbf{K}_i$, and $\mathbf{V}_i \in \mathbb{R}^{L \times \frac{d}{N_h}}$, respectively. \reviewtag{R2-10(c)}\replaced{Here, $N_h$ denotes the number of attention heads per branch, and $i$ denotes the head index, with $1 \le i \le N_h$.}{Here, $i$ denotes the head index, where $1 \le i \le N_h$.} For the standard scaled dot-product attention, the attention logits are computed as
\begin{equation}
    \mathbf{L}_i = \frac{\mathbf{Q}_i \mathbf{K}_i^\text{T}}{\sqrt{d/N_h}}.
\end{equation}
\reviewtag{R2-8}Inspired by \cite{tgsa2020,snreqjscc2025}, \replaced{we propose an SNR-dependent logit weighting mechanism within the SCA block, using the SNR context vector $\mathbf{I}_{\text{SNR}}$ to calibrate the attention logits before softmax.}{we propose the SCA block, which introduces the SNR-calibration mechanism by adjusting the attention logits with the SNR context vector $\mathbf{I}_{\text{SNR}}$.} Specifically, a logit weighting scalar $\alpha$ is generated for each received frame by passing $\mathbf{I}_{\text{SNR}}$ through an FC layer followed by a sigmoid activation function. The logit weights are computed as
\begin{equation}
    \boldsymbol{\Gamma}_i = 1 + \alpha \mathbf{C}_i,
\end{equation}
where $\mathbf{C}_i \in \mathbb{R}^{L \times L}$ is a learnable parameter matrix  for the $i$-th head. The calibrated attention logits are then obtained by element-wise multiplication:
\begin{equation}
    \mathbf{L}_i' = \mathbf{L}_i \odot \boldsymbol{\Gamma}_i.
\end{equation}
The calibrated attention output is computed as
\begin{equation}
    \mathbf{O}_i = \text{Softmax}(\mathbf{L}_i') \mathbf{V}_i.
\end{equation}
Collecting the outputs from all heads, the SNR-calibrated MHA output $\mathbf{O}_{\text{mh}}$ is given as
\begin{equation}
    \mathbf{O}_{\text{mh}} = \text{Cat}(\mathbf{O}_1, \mathbf{O}_2, \dots, \mathbf{O}_{N_h})\mathbf{W}_{\text{o}}^\text{T} + \mathbf{I} \in \mathbb{R}^{L \times d}.
    \label{eq:mh_gmlp}
\end{equation}
Here, $\mathbf{W}_{\text{o}} \in \mathbb{R}^{d \times d}$ is a learnable multi-head projection matrix, and $\text{Cat}(\cdot)$ denotes concatenation along the feature dimension. Note that $\mathbf{O}_{\text{mh}}$ is then passed through \replaced{an FFN}{a feedforward network (FFN)} consisting of two FC layers with a GELU activation in between to obtain the contextualized token representation $\mathbf{O}_{\text{f}}$.

After processing by the time and frequency branches, the outputs are reshaped back to the token-grid format $S\times T\times d$. In the dual-axis fusion stage, an adaptive gating mechanism combines the frequency-axis and time-axis features. The gating tensor $\mathbf{G}\in[0,1]^{S\times T\times d}$ is generated by applying a sigmoid activation to a bottleneck multilayer perceptron (MLP) that takes the concatenated frequency-axis features, time-axis features, and expanded SNR context as input. This operation is expressed as
\begin{equation}
    \mathbf{G} = \sigma \left( \mathbf{W}_2 \operatorname{GELU} \left( \mathbf{W}_1 \operatorname{Cat}\left( \mathbf{M}_{\text{fo}}, \mathbf{M}_{\text{to}}, \mathbf{I}_{\text{SNR}}  \right) \right) \right),
    \label{eq:gate}
\end{equation}
where $\mathbf{W}_1$ and $\mathbf{W}_2$ denote the learnable weight matrices of the two FC layers in the MLP, $\operatorname{GELU}(\cdot)$ represents the GELU activation function, and $\mathbf{M}_{\text{fo}}$ and $\mathbf{M}_{\text{to}}$ denote the frequency-contextualized and time-contextualized token representations, respectively. In \eqref{eq:gate}, $\mathbf{I}_{\text{SNR}}$ is broadcast along the subcarrier and OFDM-symbol dimensions before concatenation.
The final output of the DATF-Mixer is computed as
\begin{equation}
\mathbf{M}_{\mathrm{out}}
=
\mathbf{W}_{\mathrm{3}}\left(
\mathbf{G}\odot\mathbf{M}_{\mathrm{fo}}
+(1-\mathbf{G})\odot\mathbf{M}_{\mathrm{to}}
\right)
+\mathbf{M},
    \label{eq:DATF_out}
\end{equation}
where $\mathbf{W}_{\mathrm{3}}$ is a learnable projection matrix. The output $\mathbf{M}_{\mathrm{out}}$ serves as the dual-axis contextualized feature grid and is passed to the subsequent DATF-Mixer block or the final LLR readout layer.

\section{Simulation Results}
\label{sec:results}
% This section evaluates the proposed transceiver from several perspectives. We first introduce the baseline methods and simulation settings. We then compare the proposed scheme with the baseline receivers under the main training-channel setting. Next, we examine its generalization capability under unseen velocity ranges and clustered delay line (CDL) channel profiles, followed by an analysis of the learned SIP power allocation. Finally, we conduct ablation studies to verify the key design components and analyze the computational complexity of the proposed receiver.

\subsection{Baseline Methods and Simulation Settings}

\begin{table}[t]
    \caption{Simulation Parameters}
    \label{tab:sim_params}
    \centering
    \setlength{\tabcolsep}{3pt}
    \begin{tabular}{>{\centering\arraybackslash}p{0.49\columnwidth}|>{\centering\arraybackslash}p{0.42\columnwidth}}
        \hline
        \textbf{Parameter} & \textbf{Value} \\
        \hline
        \multicolumn{2}{c}{\textbf{System Settings}} \\
        \hline
        Carrier Frequency ($f_c$) & 2.6 GHz \\
        Subcarrier Spacing ($\Delta f$) & 30 kHz \\
        Number of Subcarriers ($S$) & 36 \\
        Number of OFDM Symbols ($T$) & 14 \\
        Number of Transmit Antennas ($N_{\text{BS}}$) & 32 \\
        Number of RF Chains ($N_{\text{RF}}$) & 4 \\
        Number of Receive Antennas ($N_{\text{UE}}$) & 4 \\
        Number of Data Streams ($N_s$) & 4 \\
        Training Channel Profiles & CDL-A/B/C mixture \\
        Training Delay Spread & 300 ns \\
        Modulation Scheme & 16-QAM \\
        Channel Coding & LDPC \\
        Code Rate & $1/2$ \\
        \hline
        \multicolumn{2}{c}{\textbf{Training Settings}} \\
        \hline
        Training Velocity Range & $60 \sim 90$ m/s \\
        Training SNR Range & $0 \sim 30$ dB \\
        Batch Size & 128 \\
        Training Steps & 100,000 \\
        Optimizer & AdamW \\
        Learning Rate & $0 \to 10^{-3} \to 10^{-5}$ \\
        \hline
        \multicolumn{2}{c}{\textbf{Network Hyperparameters}} \\
        \hline
        Feature Dimension ($d$) & 116 (default), 64 (small) \\
        DATF-Mixer Layers ($L_1$) & 8 \\
        \added{Attention Heads per Axis ($N_h$)} & \added{4} \\
        \added{FFN Hidden Dimension} & \added{232 (default), 128 (small)} \\
        \added{SNR Encoder Hidden Dimension ($d'$)} & \added{116 (default), 64 (small)} \\
        \added{Fusion Gate Hidden Dimension} & \added{116 (default), 64 (small)} \\
        \hline
    \end{tabular}
\end{table}
To evaluate the proposed SIP-OFDM framework, we compare it with conventional OFDM receivers, idealized perfect-CSI references, an OTFS reference, and learning-based SIP receivers. The conventional OFDM baselines employ orthogonal pilots, following the pilot pattern in Fig.~\ref{fig:pilot_pattern}(a).

% R1-3: Specify the pilot pattern, reconstruction, and equalization used by both baselines.
\reviewtag{R2-10(b)}\reviewtag{R1-3}\replaced{The OFDM baselines use pilots in the third and twelfth OFDM symbols, with pilot subcarriers interleaved across the four spatial streams. At each pilot symbol, the least squares (LS) receiver estimates the channel on the pilot subcarriers and interpolates linearly in frequency. The linear minimum mean square error (LMMSE) receiver reconstructs the frequency response using a channel covariance matrix estimated from $10^5$ independent channel realizations. Each receiver then applies linear interpolation in time between the pilot symbols, followed by per-RE LMMSE equalization.}{At the UE, they first estimate the channel using either least squares (LS) or linear minimum mean square error (LMMSE) estimation, and then perform per-RE LMMSE equalization. The channel covariance matrix required by the LMMSE estimator is computed from $10^5$ independent channel realizations.}

We also include two idealized references to separate receiver limitations from waveform and channel-estimation effects. The OFDM perfect-CSI reference assumes full knowledge of the resulting effective frequency-domain channel under the same frame-fixed precoding and combining setting and jointly equalizes the complete frequency-space channel within each OFDM symbol, thereby accounting for the ICI terms induced by high mobility. For the OTFS reference, we use a perfect-CSI time-frequency (TF)-domain equalizer. This choice avoids tying the comparison to a particular delay-Doppler (DD) channel-estimation algorithm, which may become sensitive to fractional DD effects and precoding mismatch in the considered MIMO setting. These model-based references compute bit LLRs through an equivalent SISO Gaussian soft demapping model with max-log approximation before low-density parity-check (LDPC) decoding. The learning-based SIP baselines include a CNN-based ResNet receiver \cite{endtoend2022} and SANet \cite{deep2025}. Both are trained and evaluated under the same E2E framework, channel generation procedure, and LDPC-coded transmission setting as the proposed receiver.

In the considered downlink MIMO system, the BS is configured with $N_{\text{BS}}=32$ antennas and $N_{\text{RF}}=4$ RF chains, while the UE employs $N_{\text{UE}}=4$ antennas to receive $N_s=4$ data streams. Each frame contains $S=36$ subcarriers and $T=14$ OFDM symbols. The number of subcarriers is chosen as an integer multiple of a resource block \reviewtag{R2-10(b)}\added{(RB)}, so that the proposed framework is evaluated on a multi-RB transmission grid rather than on a single narrowband block. The modulation is \reviewtag{R2-10(b)}\replaced{16-ary quadrature amplitude modulation (16-QAM)}{16-QAM}, and LDPC coding with code rate $r = \frac{1}{2}$ is applied. 

% R1-4: Define the BER metric, coded block lengths, and decoder settings.
\reviewtag{R2-10(b)}\reviewtag{R1-4}\added{At each SNR point, we estimate the bit error rate (BER) over 12,800 independent Monte Carlo trials (one OFDM frame per trial) by comparing the decoded information bits with the transmitted information bits. We use systematic regular LDPC codes with variable- and check-node degrees of 2 and 4, respectively. The coded block length is 6912 bits for the two-pilot OFDM baselines, which carry data in 12 OFDM symbols, and 8064 bits for the SIP schemes and the two perfect-CSI references. All schemes use normalized min-sum iterative decoding with a scaling factor of 0.85 and a maximum of 40 iterations. For each coded bit $b$, the neural receiver uses the LLR convention $\log[\Pr(b=1\mid\mathbf{Y})/\Pr(b=0\mid\mathbf{Y})]$, so a positive value favors bit 1. The LDPC decoder uses the same convention and takes the LLRs directly as input.}

% R1-5: State the common training settings.
\reviewtag{R1-5}\replaced{We train CNN, SANet, and both variants of the proposed scheme for 100,000 steps using AdamW with a batch size of 128. For all four models, the training SNR and UE velocity are sampled uniformly from $[0,30]$ dB and $[60,90]$ m/s, respectively. We sample the 3rd Generation Partnership Project (3GPP) profiles CDL-A, CDL-B, and CDL-C with equal probability and fix the delay spread at 300 ns.}{For training, the SNR and UE velocity are sampled uniformly over $[0,30]$ dB and $[60,90]$ m/s, respectively. The propagation environment is represented by an equally weighted mixture of three 3rd Generation Partnership Project (3GPP) channel profiles, namely CDL-A, CDL-B, and CDL-C, with the delay spread fixed at 300 ns. The network is trained for 100,000 steps using the AdamW optimizer with a batch size of 128.} \reviewtag{R2-9}\added{For the proposed transceiver, we initialize the pilot phases uniformly over $[0,2\pi)$ and set $\tilde{a}_{s,t,\kappa}=-5$, giving $a_{s,t,\kappa}\approx 0.0067$ at initialization.} The learning rate is linearly warmed up from 0 to $10^{-3}$ over the first 2,000 steps, maintained at $10^{-3}$ during the initial training phase, and subsequently decayed to $10^{-5}$ according to a cosine schedule. The default feature dimension is $d=116$, and the number of DATF-Mixer layers is $L_1=8$. To facilitate a complexity comparison with the CNN-based baseline \cite{endtoend2022}, a lightweight variant with $d=64$ and $L_1=8$ is also evaluated. A detailed summary of the simulation and network parameters is provided in Table~\ref{tab:sim_params}.

% R1-5: Specify the jointly trained baselines, their transmitter variables, and the checkpoint-selection criterion.
\reviewtag{R1-5}\added{In our implementation, CNN and SANet each learn their own SIP waveform through joint transmitter and receiver optimization. All four models have the same trainable transmitter variables, namely the pilot phase and the pilot-to-data power allocation at each RE and spatial stream. Each model is evaluated using the checkpoint with the lowest post-decoding BER at 30 dB during validation.}

In the subsequent analysis, the notation for all evaluated methods is standardized for brevity and clarity. The proposed framework and its lightweight variant are denoted as ``Proposed, default'' and ``Proposed, small,'' respectively. The learning-based SIP baselines are denoted as ``CNN'' \cite{endtoend2022} and ``SANet'' \cite{deep2025}. The conventional OFDM receivers using orthogonal pilots are referred to as ``OFDM-LS'' and ``OFDM-LMMSE,'' while the OFDM perfect-CSI reference is denoted as ``OFDM-perfect CSI.'' Finally, the OTFS perfect-CSI TF-domain equalization reference is labeled as ``OTFS-perfect CSI.''

\subsection{Performance Comparison and Analysis}
\label{subsec:performance}
\begin{figure*}[!t]
    \centering
    \subfloat[CDL-A/B/C mixture]{\includegraphics[width=0.48\textwidth,keepaspectratio]{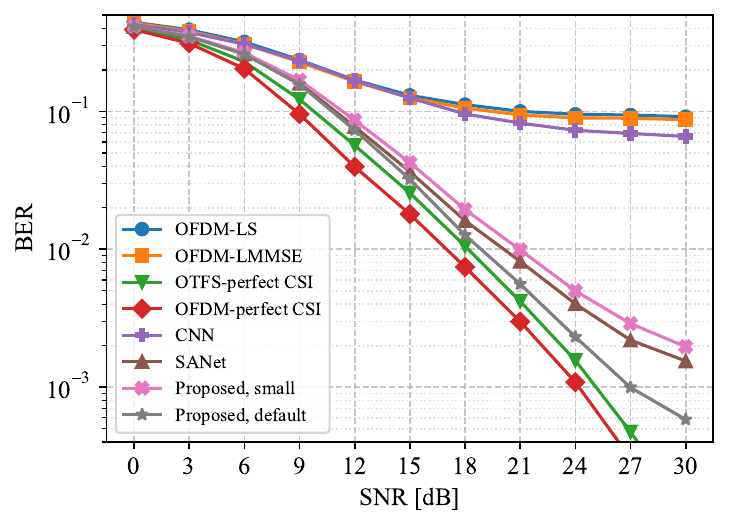}\label{fig:ber_main}}
    \hfil
    \subfloat[CDL-A]{\includegraphics[width=0.48\textwidth,keepaspectratio]{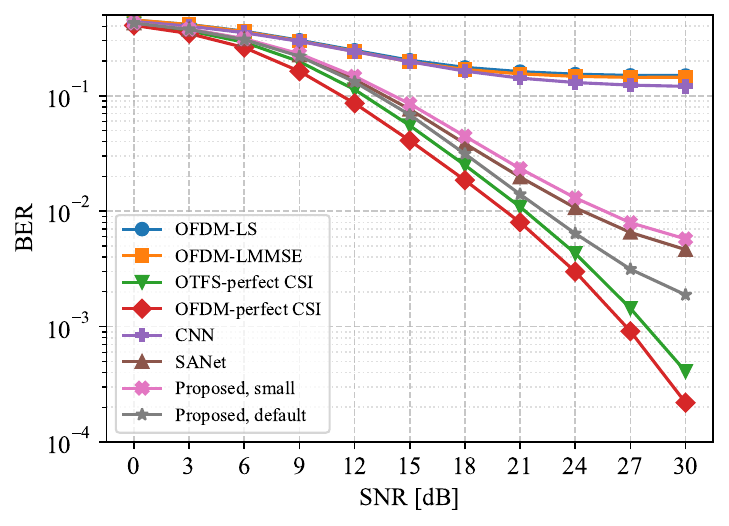}\label{fig:ber_cdla}}
    \\[0.6ex]
    \subfloat[CDL-B]{\includegraphics[width=0.48\textwidth,keepaspectratio]{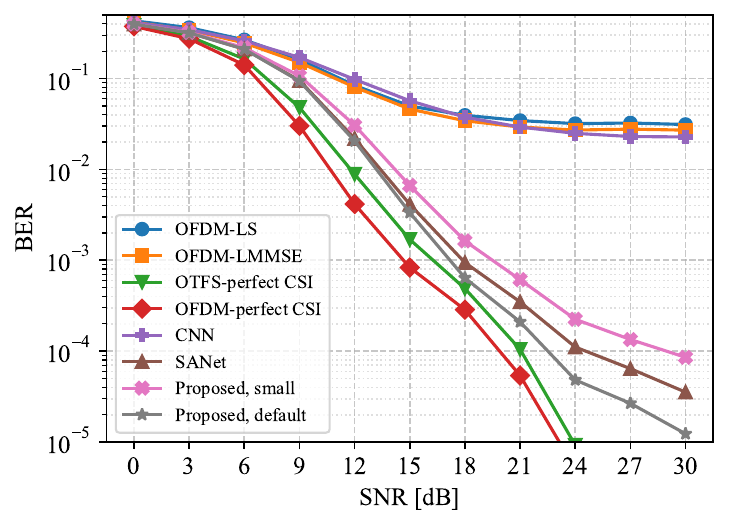}\label{fig:ber_cdlb}}
    \hfil
    \subfloat[CDL-C]{\includegraphics[width=0.48\textwidth,keepaspectratio]{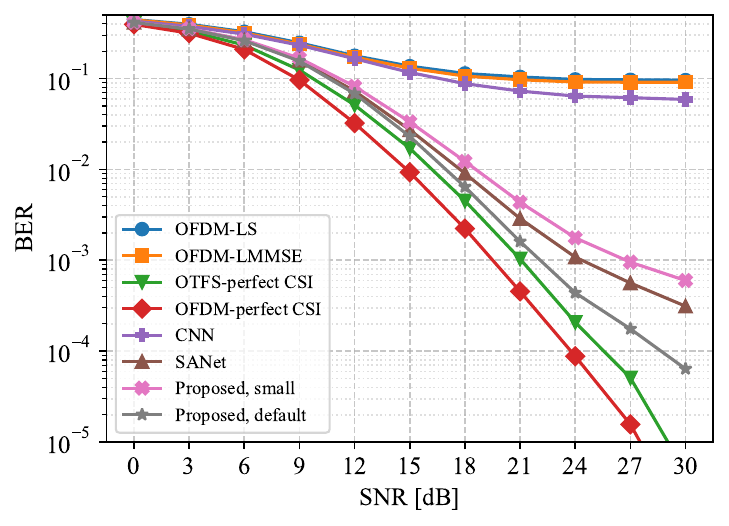}\label{fig:ber_cdlc}}
    \caption{BER comparison under the mixed training-channel profile and individual CDL profiles with 300 ns delay spread and $60 \sim 90$ m/s velocity range.}
    \label{fig:ber_seen_profiles}
\end{figure*}

Figure~\ref{fig:ber_seen_profiles} compares the \reviewtag{R2-10(b)}\replaced{BER}{bit error rate (BER)} performance of the proposed receiver with the baseline schemes under the mixed training-channel profile and the individual CDL-A, CDL-B, and CDL-C profiles. As shown in Fig.~\ref{fig:ber_seen_profiles}\subref{fig:ber_main}, the conventional OFDM baselines and the CNN-based receiver exhibit pronounced BER floors at high SNRs, whereas the rest of the practical receivers continue to improve over the considered SNR range and the two perfect-CSI references achieve still lower BER. For the remaining practical receivers, channel aging progressively increases the precoding mismatch and inter-stream coupling over the frame, which, together with residual ICI, governs the high-SNR behavior. The conventional OFDM curves additionally reflect the limitations of their pilot-based channel estimates. Among the practical receivers, the default proposed receiver achieves the lowest BER in the high-SNR region, demonstrating its stronger capability to separate coupled streams and suppress mobility-induced interference.

% R1-3: Interpret the LS/LMMSE gap in the context of the full pilot-aided receiver chain.
\reviewtag{R1-3}For the conventional OFDM baselines with orthogonal pilots, both the LS-based and LMMSE-based receivers show limited BER improvement as the SNR increases. \replaced{With only two pilot OFDM symbols per frame, both receivers rely on linear time interpolation between the pilots, which can miss rapid channel variations. Their per-RE equalizers process subcarriers independently, leaving residual ICI. Compared with OFDM-LS, OFDM-LMMSE uses a frequency-domain covariance prior to reconstruct the channel across subcarriers at the pilot symbols. This prior alone, however, is insufficient to compensate for the limited ability to track channel variations between the pilots. The two receivers therefore achieve similar decoded BERs at high SNR.}{This suggests that the main bottleneck is not thermal noise, but the limited pilot overhead available for tracking fast time-varying channels. Moreover, the LMMSE-based receiver provides only a small gain over the LS-based receiver, which indicates that the statistical channel prior used by LMMSE estimation is insufficient to compensate for rapid temporal channel variations in the considered high-mobility regime.} \reviewtag{R2-2}\added{An additional perfect-CSI OFDM comparison under the CDL-A/B/C mixture illustrates the impact of ICI-aware equalization. In both cases, the received signal is generated with the full channel under the same frame-fixed precoding and combining settings. At 30~dB, per-RE equalization using the diagonal channel blocks yields a decoded BER of $5.71\times10^{-4}$, whereas joint frequency-space equalization using the full channel yields $5.93\times10^{-5}$.}

For the learning-based SIP receivers, the default proposed receiver clearly outperforms the CNN-based receiver, while the lightweight variant also maintains a clear advantage over this baseline. The CNN-based receiver only slightly improves upon the conventional OFDM baselines at high SNRs, suggesting that its local receptive field limits its ability to capture long-range time-frequency correlations in rapidly time-varying channels. Compared with the SANet receiver, the default proposed receiver achieves a 3.27 dB SNR gain at a target BER of $2.00\times10^{-3}$. This result indicates that treating the receiver as a generic black-box mapping is suboptimal. By contrast, the proposed DATF-Mixer incorporates domain structure into the receiver design, enabling more effective time-frequency feature extraction and inter-stream interference suppression. In addition, the lightweight variant achieves performance close to that of the SANet receiver, which highlights the parameter efficiency of the proposed architecture.

For the two idealized references, the OFDM perfect-CSI reference generally outperforms the OTFS perfect-CSI reference. Although OTFS can exploit sparse structures in the DD domain~\cite{li2023DD_domain}, its direct integration into the considered hybrid-precoded MIMO-OFDM architecture is nontrivial. After precoding mismatch and TF-domain equalization, the residual interference becomes correlated in the DD domain. However, to keep the receiver chain practical, the soft demapper assumes independent resource elements and computes LLRs using an equivalent SISO Gaussian model after linear equalization. This mismatch may limit the coding gain of the OTFS reference in the considered setup. In contrast, the proposed receiver retains the CP-OFDM signal model and does not require a delay-Doppler-domain receiver redesign, and its medium-SNR performance approaches that of the OFDM perfect-CSI reference.

Figures~\ref{fig:ber_seen_profiles}\subref{fig:ber_cdla}--\subref{fig:ber_cdlc} further evaluate the BER performance under the individual CDL profiles, while keeping the delay spread, velocity range, and other simulation settings identical to those in the mixed-channel test. Excluding the two idealized perfect-CSI references, the default proposed receiver achieves the lowest BER among practical receivers in all three cases, and the lightweight variant still provides a clear advantage over the CNN-based receiver. These results indicate that the performance gain of the proposed transceiver is not dominated by a particular channel profile in the mixed test, but is robust to different CDL propagation conditions.

\begin{figure}[!t]
    \centering
    \includegraphics[width=\columnwidth,keepaspectratio]{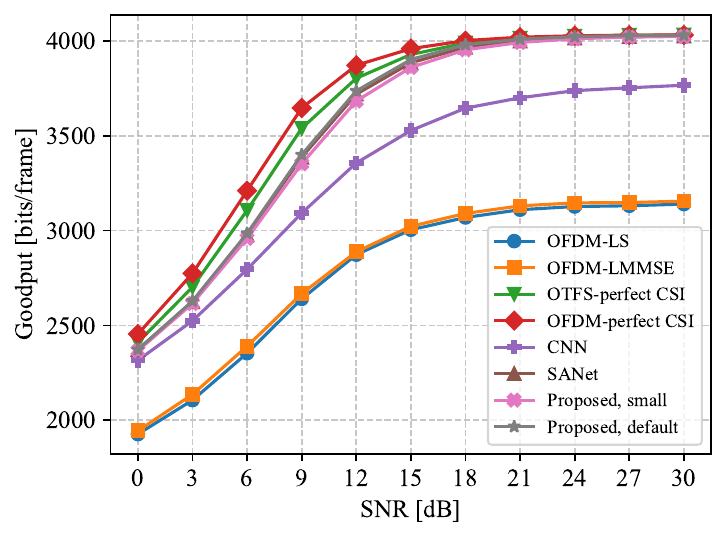}
    \caption{Goodput comparison under the training-channel setting: CDL-A/B/C mixture, 300 ns delay spread, and $60 \sim 90$ m/s velocity range.}
    \label{fig:goodput_main}
\end{figure}

Figure~\ref{fig:goodput_main} depicts the corresponding goodput performance under the mixed training-channel setting. Goodput is measured as the average number of correctly received information bits per frame, i.e.,
\begin{equation}
    \text{Goodput} = r \rho N_s N_b S T (1 - \text{BER}),
\end{equation}
where $\rho$ denotes the spectral-efficiency factor, defined as the ratio of data-carrying REs to all REs in one frame. For the OFDM baselines with orthogonal pilots, $\rho=12/14$ due to the pilot overhead. For the SIP-based schemes and the two idealized references, $\rho=1$ since no dedicated pilot symbols are reserved. Therefore, the orthogonal-pilot baselines have an intrinsic goodput ceiling compared with SIP-based schemes. At 27 dB, the default proposed receiver improves the goodput over the LS-based and LMMSE-based OFDM receivers by 28.66\% and 27.96\%, respectively, and also provides a 7.32\% gain over the CNN-based receiver. These results confirm the effectiveness of the proposed receiver in high-mobility scenarios, where both pilot overhead and residual interference strongly affect the delivered information rate. 

\subsection{Generalization under Unseen Channel Profiles and Velocity Conditions}

\begin{figure*}[!t]
    \centering
    \subfloat[CDL-D]{\includegraphics[width=0.5\textwidth,keepaspectratio]{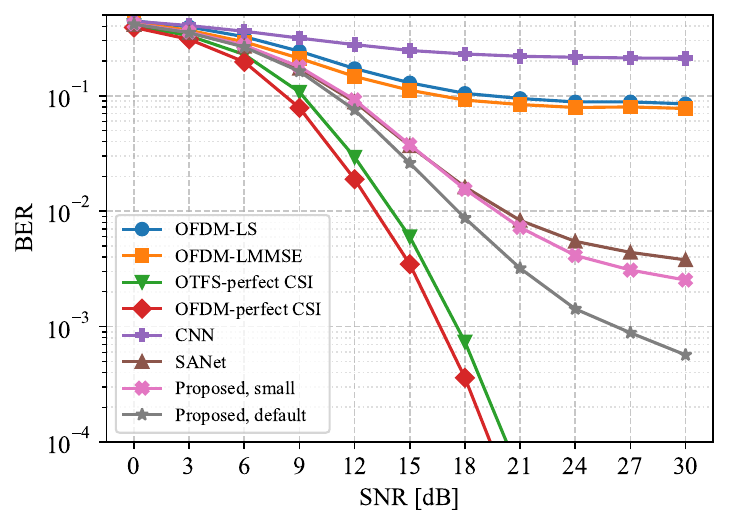}\label{fig:ber_cdld}}
    \hfil
    \subfloat[CDL-E]{\includegraphics[width=0.5\textwidth,keepaspectratio]{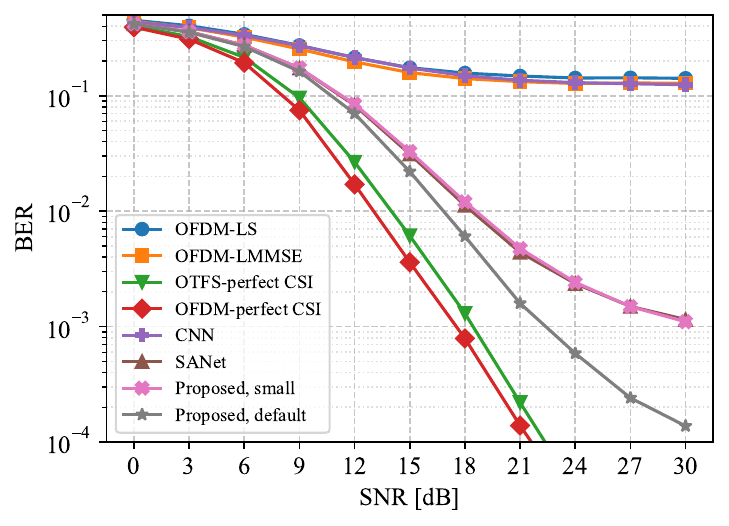}\label{fig:ber_cdle}}
    \caption{BER comparison under unseen CDL profiles with the same delay spread and velocity range as in the training-channel setting.}
    \label{fig:ber_cdlde}
\end{figure*}

This subsection evaluates the generalization capability of the proposed receiver under velocity conditions and CDL profiles that are not included in the training distribution. As shown in Fig.~\ref{fig:ber_cdlde}, the default proposed receiver maintains the lowest BER among all practical receivers under the unseen CDL-D and CDL-E profiles. In contrast, the CNN-based receiver experiences a pronounced performance degradation under both profiles, and its BER under CDL-D is even higher than those of the two conventional OFDM receivers with orthogonal pilots. This indicates that a simple CNN-based receiver has limited generalization capability under unseen CDL profiles. Furthermore, the default proposed receiver achieves SNR gains of 5.57 dB over the SANet receiver at a target BER of $5.00\times10^{-3}$ under CDL-D and 4.61 dB at a target BER of $2.00\times10^{-3}$ under CDL-E. The lightweight variant also outperforms the SANet receiver under CDL-D and provides comparable performance under CDL-E. These results show that the proposed transceiver generalizes effectively to unseen CDL profiles.

\begin{figure*}
    \centering
    \subfloat[$0 \sim 30$ m/s]{\includegraphics[width=0.5\textwidth,keepaspectratio]{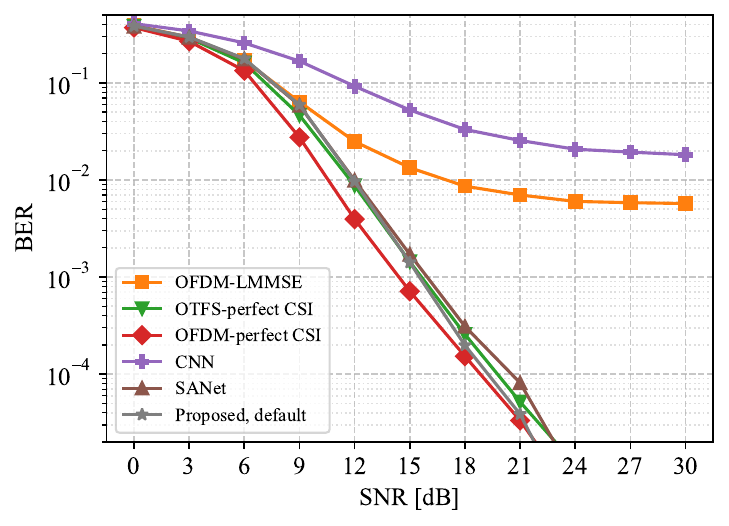}\label{fig:ber_vrg30}}
    \hfil
    \subfloat[$90 \sim 120$ m/s]{\includegraphics[width=0.5\textwidth,keepaspectratio]{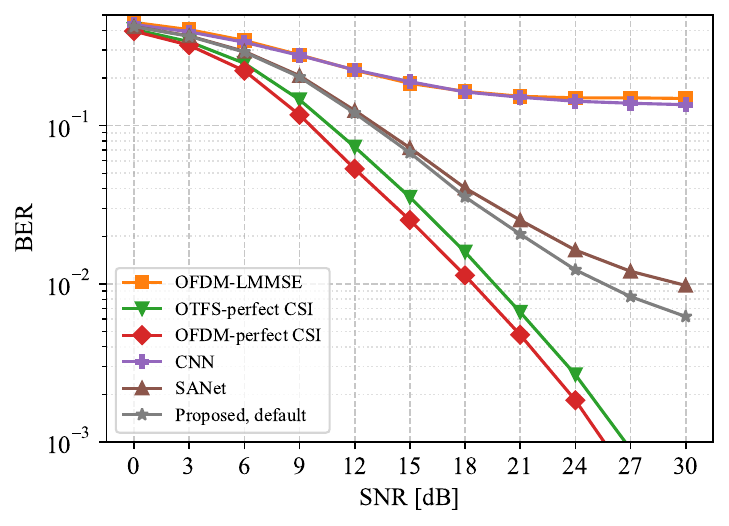}\label{fig:ber_vrg120}}
    \caption{BER comparison under unseen velocity ranges with the same delay spread and CDL profiles as in the training-channel setting.}
    \label{fig:ber_vrg}
\end{figure*}

Figure~\ref{fig:ber_vrg} evaluates the BER performance under unseen velocity ranges, while keeping the delay spread and CDL profiles identical to those in Fig.~\ref{fig:ber_seen_profiles}\subref{fig:ber_main}. For visual clarity, the curves of the lightweight proposed receiver and the LS-based OFDM receiver are omitted in this figure. As shown in Fig.~\ref{fig:ber_vrg}\subref{fig:ber_vrg30}, all receivers achieve lower BER in the lower-velocity range of $[0,30]$ m/s because both ICI and channel aging are weakened. Under this easier unseen condition, the default proposed receiver still outperforms the other practical receivers, and its performance at high SNR approaches that of the OFDM perfect-CSI reference while surpassing the OTFS perfect-CSI reference.

In contrast, the higher-velocity range of $[90,120]$ m/s poses a more challenging unseen condition. As shown in Fig.~\ref{fig:ber_vrg}\subref{fig:ber_vrg120}, all practical receivers exhibit higher BER in the high-SNR region as the velocity increases beyond the training range, confirming the stronger impact of channel aging and residual ICI. Nevertheless, the default proposed receiver maintains the best BER performance among practical receivers. At a target BER of $10^{-2}$, it achieves a 4.09 dB SNR gain over the SANet receiver. This result suggests that the proposed transceiver provides stronger extrapolation capability when the temporal channel variation becomes more severe than that observed during training.

\subsection{Analysis of the Learned SIP Power Allocation}

\begin{figure}
    \centering
    \includegraphics[width=\columnwidth]{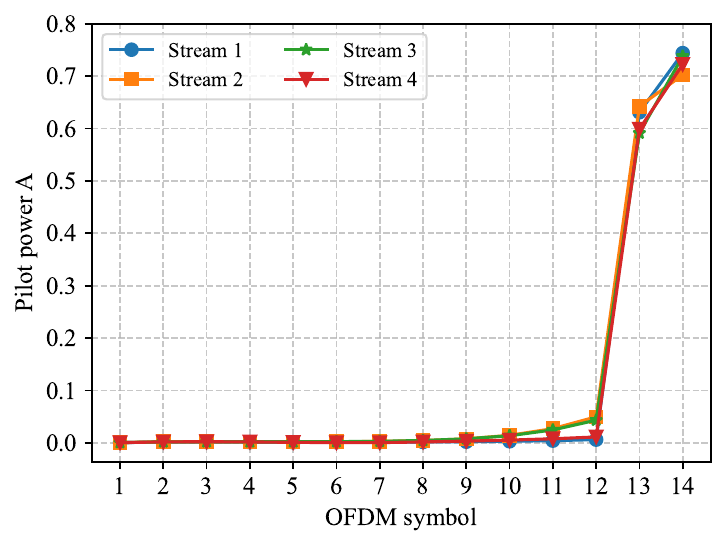}
    \caption{Learned SIP power allocation.}
    \label{fig:sip_power}
\end{figure}

Figure~\ref{fig:sip_power} illustrates the learned SIP power allocation. Each curve represents the average power allocation across all subcarriers for each OFDM symbol. The four data streams are indexed in descending order of the singular values associated with the SVD precoding. It is observed that the learned SIP power allocation exhibits a non-uniform distribution, maintaining relatively low pilot power over most OFDM symbols while assigning higher pilot power to selected symbols. This indicates that the learned SIP pattern does not employ a simple uniform power allocation across all resources, but instead exhibits a structured pilot-data power split learned through E2E optimization.

Specifically, the learned SIP power allocation keeps the pilot power close to zero over most OFDM symbols, which helps preserve data transmission power and reduce pilot-data interference. \reviewtag{R2-9}\replaced{Averaged over subcarriers and streams, the learned pilot power fractions at OFDM symbols 13 and 14 are 61.6\% and 72.7\%, respectively. The average over the entire frame is 10.1\%.}{A pronounced increase appears in the last two OFDM symbols.} Since the precoding matrices are designed from the CSI of the first OFDM symbol and then reused across the frame, the symbols near the end of the frame are more strongly affected by channel aging and the resulting precoding mismatch. Allocating more pilot power to these late symbols is therefore consistent with the need to provide stronger pilot observations where temporal channel variation is most severe, helping the receiver infer channel evolution and improve data detection. In addition, the average power allocations across the four data streams are relatively similar, indicating that the learned allocation does not sacrifice one stream for another, but instead maintains a balanced multi-stream transmission structure. 

\subsection{Ablation Study}

\begin{figure}
    \centering
    \includegraphics[width=\columnwidth]{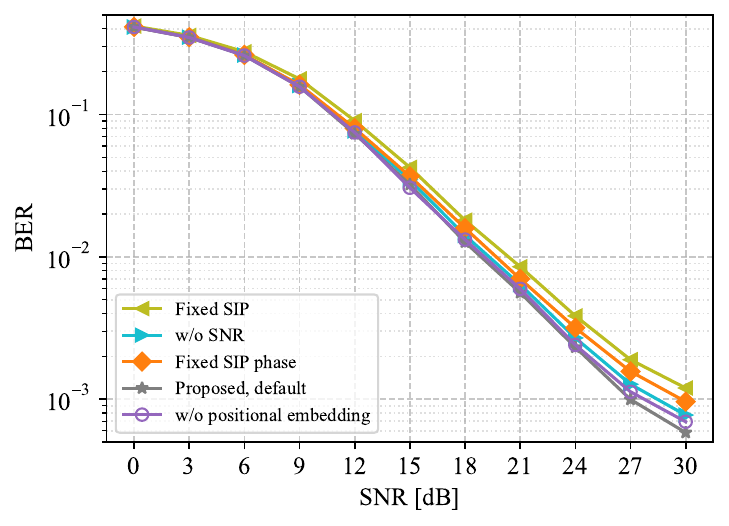}
    \caption{Ablation study of the effectiveness of the learned SIP waveform and receiver-side components.}
    \label{fig:ablation_study}
\end{figure}

Figure~\ref{fig:ablation_study} presents ablation results for the main training-channel setting. The ablation study is designed to verify the effectiveness of the learned SIP-based waveform and the SNR-aware receiver design. The ``Fixed SIP'' variant uses the same receiver architecture as the default proposed receiver, but replaces the learned SIP waveform with a fixed pilot sequence and fixed pilot-data power allocation. The ``Fixed SIP phase'' variant uses a fixed pilot phase pattern while learning the pilot-data power allocation. The ``w/o SNR'' variant keeps the learned SIP waveform and receiver backbone, but removes the explicit SNR conditioning from the receiver. \reviewtag{R2-1}\added{The ``w/o positional embedding'' variant removes the learnable positional embedding from the default receiver and retains SNR conditioning and joint SIP waveform optimization.}

% R1-2: Give the fixed pilot construction, power ratio, and separate receiver-training procedure.
\reviewtag{R1-2}\added{At each RE on each spatial stream, ``Fixed SIP'' allocates 10\% of the transmit power to the pilot and 90\% to the data, giving a pilot-to-data power ratio of $1:9$. We generate the pilot tensor $\mathbf{P}$ once by drawing each entry uniformly from a unit-modulus quadrature phase-shift keying (QPSK) constellation. Both ``Fixed SIP'' and ``Fixed SIP phase'' use this tensor throughout training and testing. Each ablation variant uses a separately trained receiver.}

Compared with the default proposed receiver, the ``Fixed SIP'' variant exhibits a clear BER degradation over the whole SNR range and a higher BER in the high-SNR region. At a target BER of $2.00\times10^{-3}$, the default proposed receiver provides a 2.25 dB SNR gain over ``Fixed SIP.'' The ``Fixed SIP phase'' variant lies between the proposed scheme and ``Fixed SIP'' and remains closer to ``Fixed SIP.'' This further indicates that, in high-mobility MIMO channels with precoding mismatch, jointly optimizing the SIP phase pattern and pilot-data power allocation provides an additional performance gain over optimizing the power allocation alone.

The ``w/o SNR'' variant remains closer to the default proposed receiver than ``Fixed SIP,'' indicating that the DATF-Mixer backbone itself already captures useful time-frequency structure. Nevertheless, removing SNR conditioning still causes a consistent performance loss. The default proposed receiver achieves 0.67 dB and 1.47 dB gains over ``w/o SNR'' at target BERs of $2.00\times10^{-3}$ and $1.00\times10^{-3}$, respectively. This suggests that explicit SNR conditioning helps the receiver adapt its feature extraction and detection behavior across different noise and interference levels. \reviewtag{R2-1}\added{The BER curve for ``w/o positional embedding'' remains close to that of the default receiver. At the same target BERs, the default receiver requires a 0.21 and 0.76~dB lower SNR than this variant, respectively.}

\subsection{Computational Complexity Analysis}
\begin{table*}[htbp]
    \caption{Computational complexity, FLOPs, and model size comparison}
    \label{tab:complexity}
    \centering
    \begin{tabular}{c|c|c|c}
        \hline
        \textbf{Method} & \textbf{Complexity} & \textbf{FLOPs/Frame} & \textbf{Parameters} \\
        \hline
        OFDM-LS & $\mathcal{O}(STN_s^3)$ & - & - \\
        OFDM-LMMSE & $\mathcal{O}\!\left(N_pN_s^2(S_p^3+SS_p)+STN_s^3\right)$ & - & - \\
        OFDM-perfect CSI & $\mathcal{O}\!\left(T(SN_s)^3\right)$ & - & - \\
        OTFS-perfect CSI & $\mathcal{O}\!\left(ST\log(ST)+T(SN_s)^3\right)$ & - & - \\
        CNN & $\mathcal{O}(STd^2)$ & 0.76 G & 0.77 M \\
        SANet & $\mathcal{O}\!\left(L_1(ST)^2 d + L_1STd^2\right)$ & 4.21 G & 2.59 M \\
        Proposed, small & $\mathcal{O}\!\left(L_1STd^2 + L_1ST(S+T)d\right)$ & 0.78 G & 0.83 M \\
        Proposed, default & $\mathcal{O}\!\left(L_1STd^2 + L_1ST(S+T)d\right)$ & 2.48 G & 2.52 M \\
        \hline
    \end{tabular}
\end{table*}

This subsection analyzes the computational complexity under the simulation frame configuration. For the conventional OFDM baselines, the complexity includes pilot-aided channel estimation and per-RE equalization. The LS-based OFDM receiver first obtains sparse pilot-domain channel estimates, interpolates them over the frequency and time dimensions, and then performs per-RE LMMSE equalization. Since each per-RE equalization requires the inversion of an $N_s\times N_s$ matrix, the equalization complexity over the $ST$ REs scales as $\mathcal{O}(STN_s^3)$. The LMMSE-based OFDM receiver further performs frequency-domain LMMSE reconstruction for each pilot symbol and each transmit-receive stream pair. The dominant computational costs arise from frequency-domain LMMSE reconstruction and per-RE equalization, yielding an overall complexity of $\mathcal{O}(N_pN_s^2(S_p^3+SS_p)+STN_s^3)$, where $N_p$ is the number of pilot OFDM symbols and $S_p$ is the number of pilot subcarriers assigned to each transmit stream. The first term comes from covariance-matrix inversion over the pilot subcarriers and full-band frequency-response reconstruction, while the second term comes from per-RE equalization.

Table~\ref{tab:complexity} summarizes the asymptotic computational complexity of all evaluated receivers and reports the \reviewtag{R2-10(b)}\replaced{floating-point operation (FLOP) counts}{FLOP counts} and parameter sizes of the learning-based receivers under the considered frame configuration. The two perfect-CSI references are included because they serve as idealized performance references for the BER comparisons rather than as practical receiver baselines. The OFDM perfect-CSI reference performs full effective-channel LMMSE equalization over the complete frequency-coupled channel within each OFDM symbol, leading to $\mathcal{O}(T(SN_s)^3)$ complexity. The OTFS perfect-CSI reference first maps the delay-Doppler data to the TF domain and then applies full effective-CSI TF-domain LMMSE equalization, followed by delay-Doppler-domain soft-output computation. The dominant computational costs arise from the domain transforms and full effective-CSI LMMSE equalization, yielding an overall complexity of $\mathcal{O}(ST\log(ST)+T(SN_s)^3)$.

For the learning-based receivers, the complexity of CNN is dominated by convolutional layers. With fixed kernel sizes, its complexity scales approximately as $\mathcal{O}(STd^2)$. SANet applies self-attention to a flattened sequence of $ST$ time-frequency tokens. The dominant computational costs arise from global self-attention and the associated linear transformations, yielding an overall complexity of $\mathcal{O}(L_1(ST)^2d + L_1STd^2)$. By contrast, the proposed DATF-Mixer replaces global interaction among all $ST$ tokens with factorized interactions along the frequency and time axes. The dominant computational costs arise from linear projections, feed-forward layers, and the two axis-wise attention operations, yielding an overall complexity of $\mathcal{O}(L_1STd^2 + L_1ST(S+T)d)$. This factorized design avoids global attention over the entire time-frequency grid and reduces the dominant attention cost from quadratic in $ST$ to the sum of two axial attention costs.

The \reviewtag{R2-10(b)}\replaced{FLOP}{floating-point operation (FLOP)} counts in Table~\ref{tab:complexity} are computed for one received frame. The stochastic channel application, additive white Gaussian noise generation, and loss computation are excluded, so the reported values reflect the receiver-core complexity. CNN uses $d=256$ convolutional channels. SANet uses $d=200$ and $L_1=8$, whereas the default and lightweight proposed receivers use $d=116$ and $d=64$, respectively, with the same $L_1=8$. Under these settings, the default proposed receiver requires 2.48 GFLOPs per frame and 2.52 M parameters, which is lower than SANet's 4.21 GFLOPs with a comparable parameter count of 2.59 M. The lightweight variant further reduces the complexity to 0.78 GFLOPs and 0.83 M parameters, making its computational cost close to that of CNN while retaining explicit time-frequency correlation modeling through DATF-Mixer.

% =========================================================
% Section V: Conclusion
% =========================================================
\section{Conclusion}
\label{sec:conclusion}
This paper proposed a jointly optimized E2E SIP-OFDM transceiver for multi-stream transmission in high-mobility MIMO-OFDM systems with time-selective channels. In this setting, the resulting channel aging leads to a mismatch between the precoder and the instantaneous channel, while the associated time variation induces ICI. The transmitter-side SIP waveform and the receiver-side neural architecture were jointly optimized in an E2E manner, enabling reliable multi-stream detection under rapidly varying channel conditions. At the transmitter, the SIP waveform learns both the pilot phase pattern and the pilot-data power allocation without reserving dedicated pilot resource elements. At the receiver, the received SIP-OFDM observations and known pilots are mapped to RE embeddings arranged as a time-frequency token grid. The DATF-Mixer performs factorized token mixing along the frequency and time axes through SCA blocks, while the SNR context encoder introduces channel-condition awareness into the receiver.

Simulation results showed that the proposed scheme achieves lower BER and higher goodput than conventional OFDM baselines and learning-based SIP receivers under high-mobility conditions. The robustness evaluations further indicated that the proposed receiver maintains its performance advantage for unseen velocity ranges and CDL channel profiles. The learned pilot power allocation also revealed a structured power split. The ablation results further showed that learning the pilot-data power allocation alone provides a partial gain over fixed SIP, whereas jointly learning the phase pattern and power allocation yields an additional improvement. They also confirmed the contribution of the SNR-aware receiver design. These results support a jointly optimized SIP-OFDM transceiver design for reliable high-mobility MIMO transmission while retaining the conventional OFDM grid and avoiding dedicated pilot overhead.

% =========================================================
% References
% =========================================================
\bibliographystyle{IEEEtran}
\bibliography{ref}

@IEEEtranBSTCTL{BSTcontrol,
  CTLuse_forced_etal = "yes",
  CTLmax_names_forced_etal = "6",
  CTLnames_show_etal = "1"
}

@article{accurate2022,
  title = {Accurate channel prediction based on transformer: Making mobility negligible},
  shorttitle = {Accurate {{Channel Prediction Based}} on {{Transformer}}},
  author = {Jiang, Hao and Cui, Mingyao and Ng, Derrick Wing Kwan and Dai, Linglong},
  year = 2022,
  month = sep,
  journal = {IEEE J. Sel. Areas Commun.},
  volume = {40},
  number = {9},
  pages = {2717--2732},
  issn = {1558-0008},
  doi = {10.1109/JSAC.2022.3191334}
}

@inproceedings{afdm2021,
  title = {{AFDM}: A full diversity next generation waveform for high mobility communications},
  shorttitle = {{{AFDM}}},
  booktitle = {Proc. IEEE ICC Workshops},
  author = {Bemani, Ali and Ksairi, Nassar and Kountouris, Marios},
  year = 2021,
  month = jun,
  pages = {1--6},
  issn = {2694-2941},
  doi = {10.1109/ICCWorkshops50388.2021.9473655}
}

@article{affine2023,
  title = {Affine frequency division multiplexing for next generation wireless communications},
  author = {Bemani, Ali and Ksairi, Nassar and Kountouris, Marios},
  year = 2023,
  month = nov,
  journal = {IEEE Trans. Wireless Commun.},
  volume = {22},
  number = {11},
  pages = {8214--8229},
  issn = {1558-2248},
  doi = {10.1109/TWC.2023.3260906}
}

@article{channel2002,
  title = {Channel estimation techniques based on pilot arrangement in {OFDM} systems},
  author = {Coleri, S. and Ergen, M. and Puri, A. and Bahai, A.},
  year = 2002,
  month = sep,
  journal = {IEEE Trans. Broadcast.},
  volume = {48},
  number = {3},
  pages = {223--229},
  issn = {1557-9611},
  doi = {10.1109/TBC.2002.804034}
}

@article{chopra2018,
  title = {Performance analysis of {FDD} massive {MIMO} systems under channel aging},
  author = {Chopra, Ribhu and Murthy, Chandra R. and Suraweera, Himal A. and Larsson, Erik G.},
  year = 2018,
  month = feb,
  journal = {IEEE Trans. Wireless Commun.},
  volume = {17},
  number = {2},
  pages = {1094--1108},
  issn = {1558-2248},
  doi = {10.1109/TWC.2017.2775629}
}

@article{deep2022,
  title = {Deep learning based channel estimation for {OFDM} systems with doubly selective channel},
  author = {Peng, Qi and Li, Jinbao and Shi, Hao},
  year = 2022,
  month = sep,
  journal = {IEEE Commun. Lett.},
  volume = {26},
  number = {9},
  pages = {2067--2071},
  issn = {1558-2558},
  doi = {10.1109/LCOMM.2022.3187161}
}

@inproceedings{deep2025,
  title = {Deep receiver for multi-layer data transmission with superimposed pilots},
  booktitle = {Proc. IEEE ICASSP},
  author = {Zou, Jian and Xiao, Jian and Mao, Qingyu and Liu, Shuai and Xiao, Bohuai and Liang, Yongsheng},
  year = 2025,
  month = apr,
  pages = {1--5},
  issn = {2379-190X},
  doi = {10.1109/ICASSP49660.2025.10890516}
}

@article{deeprx2021,
  title = {{DeepRx}: Fully convolutional deep learning receiver},
  shorttitle = {{{DeepRx}}},
  author = {Honkala, Mikko and Korpi, Dani and Huttunen, Janne M. J.},
  year = 2021,
  month = jun,
  journal = {IEEE Trans. Wireless Commun.},
  volume = {20},
  number = {6},
  pages = {3925--3940},
  issn = {1558-2248},
  doi = {10.1109/TWC.2021.3054520}
}

@article{effects2013,
  title = {Effects of channel aging in massive {MIMO} systems},
  author = {Truong, Kien T. and Heath, Jr., Robert W.},
  year = 2013,
  month = aug,
  journal = {J. Commun. Netw.},
  volume = {15},
  number = {4},
  pages = {338--351},
  issn = {1976-5541},
  doi = {10.1109/JCN.2013.000065}
}

@article{endtoend2022,
  title = {End-to-end learning for {OFDM}: From neural receivers to pilotless communication},
  shorttitle = {End-to-{{End Learning}} for {{OFDM}}},
  author = {Ait Aoudia, Fay{\c c}al and Hoydis, Jakob},
  year = 2022,
  month = feb,
  journal = {IEEE Trans. Wireless Commun.},
  volume = {21},
  number = {2},
  pages = {1049--1063},
  issn = {1558-2248},
  doi = {10.1109/TWC.2021.3101364}
}

@article{equal2003,
  title = {Equal gain transmission in multiple-input multiple-output wireless systems},
  author={Love, D.J. and Heath, R.W.},
  year = 2003,
  month = jul,
  journal = {IEEE Trans. Commun.},
  volume = {51},
  number = {7},
  pages = {1102--1110},
  issn = {1558-0857},
  doi = {10.1109/TCOMM.2003.814195}
}

@article{frequencymodulated2023,
  title = {Frequency-modulated {OFDM}: A new waveform for high-mobility wireless communications},
  shorttitle = {Frequency-{{Modulated OFDM}}},
  author = {Lorca Hernando, Javier and Armada, Ana Garc{\'i}a},
  year = 2023,
  month = jan,
  journal = {IEEE Trans. Commun.},
  volume = {71},
  number = {1},
  pages = {540--552},
  issn = {1558-0857},
  doi = {10.1109/TCOMM.2022.3224212}
}

@article{interference2025,
  title = {Interference cancellation based neural receiver for superimposed pilot in multi-layer transmission},
  author = {Xiao, Han and Tian, Wenqiang and Jin, Shi and Liu, Wendong and Shen, Jia and Shi, Zhihua and Zhang, Zhi},
  year = 2025,
  month = jan,
  journal = {China Commun.},
  volume = {22},
  number = {1},
  pages = {75--88},
  issn = {1673-5447},
  doi = {10.23919/JCC.ja.2024-0220}
}

@article{introduction2017,
  title = {An introduction to deep learning for the physical layer},
  author = {O'Shea, Timothy and Hoydis, Jakob},
  year = 2017,
  month = dec,
  journal = {IEEE Trans. Cogn. Commun. Netw.},
  volume = {3},
  number = {4},
  pages = {563--575},
  issn = {2332-7731},
  doi = {10.1109/TCCN.2017.2758370}
}

@misc{learningaided2025,
  title = {Learning-aided iterative receiver for superimposed pilots: Design and experimental evaluation},
  shorttitle = {Learning-{{Aided Iterative Receiver}} for {{Superimposed Pilots}}},
  author = {Li, Xinjie and Zhou, Xingyu and Cao, Yixiao and Zhang, Jing and Wen, Chao-Kai and Li, Xiao and Jin, Shi},
  year = 2025,
  month = jul,
  number = {arXiv:2507.10074},
  eprint = {2507.10074},
  primaryclass = {cs},
  publisher = {arXiv},
  doi = {10.48550/arXiv.2507.10074},
  url = {http://arxiv.org/abs/2507.10074},
  urldate = {2025-12-19},
  archiveprefix = {arXiv}
}

@article{orthogonal2016,
  title = {Orthogonal chirp division multiplexing},
  author = {Ouyang, Xing and Zhao, Jian},
  year = 2016,
  month = sep,
  journal = {IEEE Trans. Commun.},
  volume = {64},
  number = {9},
  pages = {3946--3957},
  issn = {1558-0857},
  doi = {10.1109/TCOMM.2016.2594792}
}

@inproceedings{orthogonal2017,
  title = {Orthogonal time frequency space modulation},
  booktitle = {Proc. IEEE WCNC},
  author = {Hadani, R. and Rakib, S. and Tsatsanis, M. and Monk, A. and Goldsmith, A. J. and Molisch, A. F. and Calderbank, R.},
  year = 2017,
  month = mar,
  pages = {1--6},
  issn = {1558-2612},
  doi = {10.1109/WCNC.2017.7925924}
}

@article{orthogonal2021,
  title = {Orthogonal time-frequency space modulation: A promising next-generation waveform},
  shorttitle = {Orthogonal {{Time-Frequency Space Modulation}}},
  author = {Wei, Zhiqiang and Yuan, Weijie and Li, Shuangyang and Yuan, Jinhong and Bharatula, Ganesh and Hadani, Ronny and Hanzo, Lajos},
  year = 2021,
  month = aug,
  journal = {IEEE Wireless Commun.},
  volume = {28},
  number = {4},
  pages = {136--144},
  issn = {1558-0687},
  doi = {10.1109/MWC.001.2000408}
}

@inproceedings{overheadfree2023,
  title = {Overhead-free channel estimation based on phase-domain injected training for {FM-OFDM}},
  booktitle = {Proc. IEEE SPAWC},
  author = {{Chen-Hu}, Kun and {Fern{\'a}ndez-Getino Garc{\'i}a}, M. Julia and Garc{\'i}a Armada, Ana},
  year = 2023,
  month = sep,
  pages = {331--335},
  issn = {1948-3252},
  doi = {10.1109/SPAWC53906.2023.10304456}
}

@article{qin2022,
  title = {A partial reciprocity-based channel prediction framework for {FDD} massive {MIMO} with high mobility},
  author = {Qin, Ziao and Yin, Haifan and Cao, Yandi and Li, Weidong and Gesbert, David},
  year = 2022,
  month = nov,
  journal = {IEEE Trans. Wireless Commun.},
  volume = {21},
  number = {11},
  pages = {9638--9652},
  issn = {1558-2248},
  doi = {10.1109/TWC.2022.3178499}
}

@article{snreqjscc2025,
  title = {{SNR-EQ-JSCC}: Joint source-channel coding with {SNR}-based embedding and query},
  shorttitle = {{{SNR-EQ-JSCC}}},
  author = {Zhang, Hongwei and Tao, Meixia},
  year = 2025,
  month = mar,
  journal = {IEEE Wireless Commun. Lett.},
  volume = {14},
  number = {3},
  pages = {881--885},
  issn = {2162-2345},
  doi = {10.1109/LWC.2025.3526962}
}

@article{spectral2021,
  title = {Spectral efficiency of superimposed pilots in cell-free massive {MIMO} systems with hardware impairments},
  author = {Zhang, Yao and Zhou, Meng and Zhao, Haitao and Yang, Longxiang and Zhu, Hongbo},
  year = 2021,
  month = jun,
  journal = {China Commun.},
  volume = {18},
  number = {6},
  pages = {146--161},
  issn = {1673-5447},
  doi = {10.23919/JCC.2021.06.012}
}

@inproceedings{spectral2023,
  title = {Spectral efficiency of cell-free massive {MIMO} with superimposed pilots over spatially correlated {Rician} fading channels},
  booktitle = {Proc. IEEE ICCT},
  author = {Zhu, Jinjin and Xie, Mingfeng},
  year = 2023,
  month = oct,
  pages = {20--25},
  issn = {2576-7828},
  doi = {10.1109/ICCT59356.2023.10419765}
}

@article{superimposed2002,
  title = {Bandwidth efficient channel estimation using super-imposed pilots in {OFDM} systems},
  author = {Josiam, Kaushik and Rajan, Dinesh},
  year = 2007,
  month = jun,
  journal = {IEEE Trans. Wireless Commun.},
  volume = {6},
  number = {6},
  pages = {2234--2245},
  doi = {10.1109/TWC.2007.05787}
}

@misc{superimposed2025,
  title = {Superimposed {DMRS} for spectrally efficient {6G} uplink multi-user {OFDM}: Classical vs. {AI}/{ML} receivers},
  shorttitle = {Superimposed {{DMRS}} for {{Spectrally Efficient 6G Uplink Multi-User OFDM}}},
  author = {Rezaie, Sajad and Honkala, Mikko and Korpi, Dani and Melgarejo, Dick Carrillo and Izydorczyk, Tomasz and Gold, Dimitri and Barbu, Oana-Elena},
  year = 2025,
  month = jun,
  number = {arXiv:2506.20248},
  eprint = {2506.20248},
  primaryclass = {eess},
  publisher = {arXiv},
  doi = {10.48550/arXiv.2506.20248},
  url = {http://arxiv.org/abs/2506.20248},
  urldate = {2026-01-15},
  archiveprefix = {arXiv}
}

@misc{tgsa2020,
  title = {{T-GSA}: Transformer with {Gaussian}-weighted self-attention for speech enhancement},
  shorttitle = {T-{{GSA}}},
  author = {Kim, Jaeyoung and {El-Khamy}, Mostafa and Lee, Jungwon},
  year = 2020,
  month = feb,
  number = {arXiv:1910.06762},
  eprint = {1910.06762},
  primaryclass = {eess.AS},
  publisher = {arXiv},
  doi = {10.48550/arXiv.1910.06762},
  url = {http://arxiv.org/abs/1910.06762},
  urldate = {2026-06-11},
  archiveprefix = {arXiv}
}

@article{vision2020,
  title = {A vision of {6G} wireless systems: Applications, trends, technologies, and open research problems},
  shorttitle = {A {{Vision}} of {{6G Wireless Systems}}},
  author = {Saad, Walid and Bennis, Mehdi and Chen, Mingzhe},
  year = 2020,
  month = may,
  journal = {IEEE Netw.},
  volume = {34},
  number = {3},
  pages = {134--142},
  issn = {1558-156X},
  doi = {10.1109/MNET.001.1900287}
}

@article{what2014,
  title = {The road to {6G}: Ten physical layer challenges for communications engineers},
  author = {Matthaiou, Michail and Yurduseven, Okan and Ngo, Hien Quoc and Morales-Jimenez, David and Cotton, Simon L. and Fusco, Vincent F.},
  year = 2021,
  month = jan,
  journal = {IEEE Commun. Mag.},
  volume = {59},
  number = {1},
  pages = {64--69},
  doi = {10.1109/MCOM.001.2000208}
}

@inproceedings{linnartz2000ofdmdoppler,
  author = {Linnartz, Jean-Paul M. G. and Gorokhov, Alexei},
  title = {New equalization approach for {OFDM} over dispersive and rapidly time varying channel},
  booktitle = {Proc. IEEE Int. Symp. Pers., Indoor Mobile Radio Commun. (PIMRC)},
  volume = {2},
  pages = {1375--1379},
  year = {2000},
  doi = {10.1109/PIMRC.2000.881643}
}

@article{onen2010mimoofdmdoppler,
  author = {{\"O}nen, Erol and Akan, Ayd{\i}n and Chaparro, Luis F.},
  title = {Time-frequency based channel estimation for high-mobility {OFDM} systems---{Part I}: {MIMO} case},
  journal = {EURASIP J. Adv. Signal Process.},
  volume = {2010},
  year = {2010},
  note = {Art. no. 549197},
  doi = {10.1155/2010/549197}
}

@article{shaw2025ofdmdoppler,
  author = {Shaw, Hamish Peter Hayes and Rowshan, Mohammad and Yuan, Jinhong},
  title = {Improving {OFDM} using delay-{Doppler} channel estimation},
  journal = {IEEE Open J. Commun. Soc.},
  volume = {6},
  pages = {7184--7199},
  year = {2025},
  doi = {10.1109/OJCOMS.2025.3603197}
}

@article{gao2024grantfree,
  title = {Compressive-sensing-based grant-free massive access for {6G} massive communication},
  author = {Gao, Zhen and Ke, Malong and Mei, Yikun and Qiao, Li and Chen, Sheng and Ng, Derrick Wing Kwan and Poor, H. Vincent},
  journal = {IEEE Internet Things J.},
  year = {2024},
  month = mar,
  volume = {11},
  number = {5},
  pages = {7411--7435},
  doi = {10.1109/JIOT.2023.3334878}
}

@article{li2025embodied,
  title = {Large model enabled embodied intelligence for {6G} integrated perception, communication, and computation network},
  author = {Li, Zhuoran and Gao, Zhen and Liu, Xinhua and Wang, Zheng and Zhou, Xiaotian and Liu, Lei and Wu, Yongpeng and Feng, Wei and Huang, Yongming},
  journal = {Chin. J. Electron.},
  year = {2027},
  month = jan,
  volume = {36},
  number = {1},
  pages = {2462--2486},
  doi = {10.23919/cje.2025.00.470}
}

@article{liu2025nearspace,
  title = {Toward near-space communication network in the {6G} and beyond era},
  author = {Liu, Xinhua and Gao, Zhen and Wan, Ziwei and Wu, Zhonghuai and Li, Tuan and Mao, Tianqi and Liang, Xiao and Zheng, Dezhi and Zhang, Jun},
  journal = {Space Sci. Technol.},
  year = {2025},
  month = sep,
  volume = {5},
  note = {Art. no. 0337},
  doi = {10.34133/space.0337}
}

@article{wan2021holographic,
  title = {Terahertz massive {MIMO} with holographic reconfigurable intelligent surfaces},
  author = {Wan, Ziwei and Gao, Zhen and Gao, Feifei and Di Renzo, Marco and Alouini, Mohamed-Slim},
  journal = {IEEE Trans. Commun.},
  year = {2021},
  month = jul,
  volume = {69},
  number = {7},
  pages = {4732--4750},
  doi = {10.1109/TCOMM.2021.3064949}
}

@article{gao2023compressed,
  title = {Integrated sensing and communication with {mmWave} massive {MIMO}: A compressed sampling perspective},
  author = {Gao, Zhen and Wan, Ziwei and Zheng, Dezhi and Tan, Shufeng and Masouros, Christos and Ng, Derrick Wing Kwan and Chen, Sheng},
  journal = {IEEE Trans. Wireless Commun.},
  year = {2023},
  month = mar,
  volume = {22},
  number = {3},
  pages = {1745--1762},
  doi = {10.1109/TWC.2022.3206614}
}

@article{wan2026ocdm,
  title = {Ultra-massive {MIMO} with orthogonal chirp division multiplexing for near-field sensing and communication integration},
  author = {Wan, Ziwei and Gao, Zhen and H{\'e}liot, Fabien and Luo, Qu and Xiao, Pei and Zhang, Haiyang and Masouros, Christos and Eldar, Yonina C. and Chen, Sheng},
  journal = {IEEE Trans. Commun.},
  year = {2026},
  volume = {74},
  pages = {10155--10172},
  doi = {10.1109/TCOMM.2026.3704230}
}

@article{Li2021performance,
  title = {Performance analysis of coded {OTFS} systems over high-mobility channels},
  author = {Li, Shuangyang and Yuan, Jinhong and Yuan, Weijie and Wei, Zhiqiang and Bai, Baoming and Ng, Derrick Wing Kwan},
  journal = {IEEE Trans. Wireless Commun.},
  year = {2021},
  month = sep,
  volume = {20},
  number = {9},
  pages = {6033--6048},
  doi = {10.1109/TWC.2021.3071493}
}

@article{li2021cross,
  title = {Cross domain iterative detection for orthogonal time frequency space modulation},
  author = {Li, Shuangyang and Yuan, Weijie and Wei, Zhiqiang and Yuan, Jinhong},
  journal = {IEEE Trans. Wireless Commun.},
  year = {2022},
  month = apr,
  volume = {21},
  number = {4},
  pages = {2227--2242},
  doi = {10.1109/TWC.2021.3110125}
}

@article{li2023DD_domain,
  title = {Delay--{Doppler} domain {Tomlinson--Harashima} precoding for {OTFS}-based downlink {MU-MIMO} transmissions: Linear complexity implementation and scaling law analysis},
  author = {Li, Shuangyang and Yuan, Jinhong and Fitzpatrick, Paul and Sakurai, Taka and Caire, Giuseppe},
  journal = {IEEE Trans. Commun.},
  year = {2023},
  month = apr,
  volume = {71},
  number = {4},
  pages = {2153--2169},
  doi = {10.1109/TCOMM.2023.3244251}
}

@article{qiao2025tokencom,
  title = {Token communications: A large model-driven framework for cross-modal context-aware semantic communications},
  author = {Qiao, Li and Mashhadi, Mahdi Boloursaz and Gao, Zhen and Tafazolli, Rahim and Bennis, Mehdi and Niyato, Dusit},
  journal = {IEEE Wireless Commun.},
  year = {2025},
  month = oct,
  volume = {32},
  number = {5},
  pages = {80--88},
  doi = {10.1109/MWC.001.2500084}
}

\end{document}